\pdfoutput=1
\documentclass[reprint,superscriptaddress,amsmath,amssymb,aps,pra,]{revtex4-2}
\usepackage[T1]{fontenc}
\usepackage{braket, nccmath}
\usepackage{graphicx, verbatim, subcaption}
\usepackage{dcolumn}
\usepackage{bm}
\usepackage{hyperref}
\makeatletter
\def\href@noop#1{\@ifnextchar\bgroup{\href@noop@two{#1}}{#1}}
\def\href@noop@two#1#2{#2}
\makeatother
\usepackage{mathrsfs}
\usepackage{mathtools}
\usepackage[compatibility=false]{caption}
\usepackage{ragged2e}
\hypersetup{
    colorlinks=true,
    linkcolor=blue,
    citecolor=blue,
    urlcolor=blue,
}

\usepackage{enumerate}
\usepackage{amsthm}
\usepackage{amsmath}
\theoremstyle{plain}
\usepackage{natbib}
\usepackage[percent]{overpic}
\newcommand{\lvec}[1]{\overset{\raisebox{-0.45ex}{\scalebox{0.55}{$\boldsymbol{\leftarrow}$}}}{#1}}

\def\x{\mathbf{x}}
\def\y{\mathbf{y}}
\def\p{\mathbf{p}}
\def\e{\mathrm{e}}

\def\d{d}

\def\H{\hat{H}}
\def\O{\mathcal{O}}
\def\Z{\mathcal{Z}}
\def\DM{\hat{\varrho}^{}}
\def\T{\mathcal{T}}

\def\V{\mathcal{V}}
\def\mc{\text{mc}}
\newcommand{\Tmc}{T^{\mc}}
\newcommand{\Weyl}{{\scalebox{0.6}{\text{W}}}}

\DeclareMathOperator{\Tr}{Tr}

\pdfpkmode={supre}
\DeclareFontFamily{U}{bskmi}{}
\DeclareFontShape{U}{bskmi}{m}{it}{<-> s*[1] bskmi10}{}
\DeclareFontShape{U}{bskmi}{b}{it}{<-> s*[1] bskmib10}{}
\DeclareSymbolFont{betavariant}{U}{bskmi}{b}{it}
\DeclareMathSymbol{\varbeta}{\mathalpha}{betavariant}{"2F}

\usepackage{tikz}
\usepackage{pgfplots}
\pgfplotsset{compat=1.18}
\usetikzlibrary{decorations.pathmorphing}

\usepackage{subcaption}

\begin{document}
\title{Semiclassical \texorpdfstring{$\hbar$}{hbar}-Expansion of Stationary States in the Wigner--Weyl Formalism}

\author{Zhengli Wu}
\affiliation{Department of Physics, Boston University, Boston, Massachusetts 02215, USA}

\author{Tan X. Nguyen}
\affiliation{Department of Physics, Boston University, Boston, Massachusetts 02215, USA}

\author{Pieter W. Claeys}
\affiliation{School of Physics, Trinity College Dublin, Dublin 2, Ireland}

\author{Anatoli Polkovnikov}
\email{asp28@buphy.bu.edu}
\affiliation{Department of Physics, Boston University, Boston, Massachusetts 02215, USA}
\date{\today}

\begin{abstract}
We develop a semiclassical phase-space framework for computing quantum corrections to coarse-grained spectral quantities and stationary-ensemble observables in quantum systems. Using the Wigner--Weyl formalism, we derive systematic expansions in powers of $\hbar^2$ of the Wigner functions for density operators of the form $\DM \propto w(\hat{H})$ and the corresponding expectation values of observables. In one dimension, we show how this formalism allows us to connect quantum eigenstates to classical microcanonical ensembles and go beyond the Bohr--Sommerfeld quantization. In two dimensions additional non-perturbative corrections in $\hbar$ appear through periodic-orbit oscillations, which limits the applicability of the $\hbar$-expansion to stationary ensembles involving many eigenstates. These non-perturbative corrections become suppressed again in higher-dimensional or many-particle systems. Finally, we apply the method to many-particle anharmonic chains, including the $\beta$-Fermi--Pasta--Ulam--Tsingou and the Bose--Hubbard models, obtaining nontrivial $\O\left(\hbar^2\right)$ corrections to mode energies, configurational distributions, and equal-time correlations. Our results show that the Wigner--Weyl formalism provides an efficient route to computing quantum corrections to equilibrium properties in models where traditional analytical or numerical approaches do not work well.
\end{abstract}

\maketitle

\twocolumngrid
\section{Introduction}
Stationary states in quantum systems are closely related to stationary distributions appearing in statistical mechanics. In particular, either in one-dimensional single-particle systems or in systems satisfying the eigenstate thermalization hypothesis (ETH), individual excited eigenstates reproduce microcanonical expectation values of local observables~\cite{DAlessio03052016,patil2026eigenstatethermalization}. While there are several numerical and analytical tools targeting Gibbs distributions, it is usually much harder to target quantum microcanonical ensembles and individual eigenstates. At the same time, classical microcanonical distributions can be efficiently sampled numerically. The main focus of this work is to show how one can use the Wigner--Weyl formalism to formulate an $\hbar$-expansion of stationary
quantum ensembles.
We develop an analytical approach based on the Wigner--Weyl representation, which establishes the quantum--classical correspondence and allows for a perturbative treatment of quantum effects. In this representation the operators are expressed by their Weyl symbols, which are functions of phase-space variables, given by the Wigner map
\begin{eqnarray}
O^{}_\Weyl(\x,\p)
= \int d^N\y\; e^{\tfrac{i \p\cdot \y}{\hbar}}
\left\langle \x - \tfrac{\y}{2} \,\middle|\, \hat{O} \,\middle|\, \x + \tfrac{\y}{2} \right\rangle\,,
\end{eqnarray}
where $N$ is the number of degrees of freedom, i.e., the phase space is $2N$-dimensional. The Weyl symbol of the density operator $\DM$ is known as the Wigner (quasi-probability distribution) function $W_{\DM} (\x,\p) \equiv \varrho^{}_W$. The expectation value of $\hat{O}$ in the state $\DM$ is given by the phase-space integral
\begin{eqnarray} \label{eq:A_expectation_PS}
\langle \hat{O} \rangle_{\DM} = \Tr(\DM\hat{O}) = \int \frac{d^N\x \, d^N\p}{(2\pi\hbar)^N} W_{\DM}(\x,\p)\, O^{}_\Weyl (\x,\p)\,.
\end{eqnarray}
The Weyl symbols admit expansions in powers of $\hbar$, with the zeroth-order term corresponding to the classical limit and higher-order terms encoding local quantum corrections from noncommutativity of phase-space variables. Formally, this expansion follows from the Moyal product, which deforms the commutative classical algebra into the noncommutative quantum algebra.

Of special interest is the $\hbar$-expansion of the density of states (DOS), also called the level density: $g(E) = \sum_n \delta(E-E_n)$, which can be interpreted as the phase-space integral of the Weyl symbol of the operator $\hat g=\delta(E- \H)=\sum_n \delta(E-E_n)|\psi_n\rangle\langle\psi_n|$,
\begin{align}
g(E)&=\int \frac{\d^N\x\,\d^N\p}{(2\pi\hbar)^N} g^{}_\Weyl(\x,\p;E),
\end{align}
with $g^{}_\Weyl(\x,\p;E)=\sum_n \delta(E-E_n) W_n(\x,\p)$. Here $\{E_n\}$ and $\{|\psi_n\rangle\}$ are the eigenvalues and eigenstates of $\hat H$, respectively, and $W_n(\x,\p)$ are the (normalized) eigenstate Wigner functions. The density of states is often split into two contributions,
\begin{eqnarray}\label{eq:DOS_split}
g(E) = \bar g (E) + \delta g (E)\,,
\end{eqnarray}
where the smooth (Weyl) part $\bar g(E)$ approximately corresponds to the classical average and the oscillatory part is attributed to quantum effects. Previous works using phase-space methods~\cite{Wigner1932, Kirkwood1933, Moyal1949, voros1976semi, voros1977, voros1979semi, Grammaticos1979, Peres1984I, Peres1984II, FeingoldMoiseyevPeres1985, FeingoldPeres1986, Wilk1981, Fujiwara1982, Barocchi1987, Neumann1989, WangWang2025, WangWang2026, ye2025} were successful in calculating the density of states up to the first few orders in $\hbar$. Unfortunately, the $\hbar$-expansion for the microcanonical ensemble does not converge in general, and these first few corrections cannot describe the oscillatory part $\delta g(E)$. In this respect, the semiclassical trace formula developed by Gutzwiller~\cite{Gutzwiller1967, Gutzwiller1969, Gutzwiller1991} was a remarkable development, expressing $\delta g(E)$ as a sum over classical periodic orbits that is non-perturbative in $\hbar$~\cite{Berry1976, Berry1977, BerryTabor1977PRSL, Berry1985, wilkinson1987, deAlmeida1988, Eckhardt1992, eckhardt1995, Tomsovic1995, mehlig2001, Sieber2001, Mueller2005} (see~\cite{brack2003semiclassical, Haakebook2018} for comprehensive reviews). The trace formula is nevertheless limited to systems with a small number of degrees of freedom as the periodic orbits become intractable in high-dimensional systems or at arbitrarily high energies. Recently, there have been notable efforts to generalize these works to many-body systems for specific quantum systems such as the Hubbard model~\cite{SchoepplKlausPhysRevLett.134.010404, UrbinaPhysRevE.70.015201, PhysRevE.92.062907Klaus, Richter2022}.

Most existing works on the $\hbar$-expansion have focused primarily on the Gibbs (canonical) ensemble~\cite{Wigner1932, Kirkwood1933, Wilk1981, Fujiwara1982, Barocchi1987, Neumann1989, Deserno2023}. The corresponding expansion schemes do not naturally extend to the microcanonical counterpart, which has a distinct behavior in systems of finite particle number and is more naturally described in phase space. In this context, Gaussian or, more generally, narrow energy filter ensembles serve several important purposes. Theoretically, energy-filtering methods are used to provide numerically accessible results in the calculations of spectral properties, targeting observables in prescribed energy windows. These results can give information about long-time behaviors without full real-time evolution, and are practical for probing thermalization properties in relation to the ETH analysis~\cite{Banuls2020PhysRevB.101.144305, LuoPhysRevB.109.134304, LuPRXQuantum.2.020321, Cakan2021, YangCiracBanulsPhysRevB.106.024307, YangIblisdirCiracBanulsPhysRevLett.124.100602, SchoepplKlausPhysRevLett.134.010404}. Experimentally, long-time observables in isolated quenches are compared with diagonal, Floquet-diagonal, or generalized microcanonical predictions~\cite{Wang2022, Sajjad2022}. More broadly, the microcanonical ensemble and its variants also appear in Fokker--Planck equations describing energy transport~\cite{DAlessio03052016, Hodson2021PRR, Hodson2021PRE}.

The paper is organized as follows. In Sec.~\ref{sec:formalism}, we introduce the $\hbar$-expansion formalism for the Wigner function and Bohr--Sommerfeld quantization. The correction functions are found to be phase-space derivatives of the classical Hamiltonian. In Secs.~\ref{sec:1d}--\ref{sec:nd}, we present analytical and numerical studies on examples ranging from one to many degrees of freedom. Sec.~\ref{sec:1d} focuses on single-particle systems in one dimension, Sec.~\ref{sec:2d} studies the two-dimensional anharmonic oscillator in different regimes of nonlinearity, and Sec.~\ref{sec:nd} extends the formalism to many-body systems such as the $\beta$-Fermi--Pasta--Ulam--Tsingou (FPUT) model and the Bose--Hubbard chain. Sec.~\ref{sec:nonperturbative_corrections} provides an argument for the validity of the expansion, in relation to the ETH and periodic orbit theory. We summarize our results and provide an outlook in Sec.~\ref{sec:discussion}.

\section{Formalism}\label{sec:formalism}

\subsection{Wigner function formalism}
\label{sec:Wigner_formalism}
Consider a stationary ensemble (also called a diagonal ensemble) of a system with Hamiltonian $\hat H$ given by $\DM = \tfrac{1}{\Z}\sum_n w_n |\psi_n \rangle \langle \psi_n|$ where $w_n$ are real, non-negative numbers and $\Z = \sum_n w_n$ ensures that $\DM$ has unit trace. We assume that there is a smooth differentiable and $\hbar$-independent function $w(E)$ satisfying $w(E_n)=w_n$ at each eigenenergy $E_n$, so that the density operator can be written as $\DM =\tfrac{1}{\Z} w(\hat{H})$. In this paper we will primarily analyze the \textit{Gaussian filter ensembles} with
\begin{equation}\label{eq:dm}
\DM_{\sigma, \bar{E}} = \frac{1}{\Z_{\sigma,\bar{E}}} w^G_{\sigma,\bar{E}}(\H)\,,
\end{equation}
where $w^G_{\sigma,\bar{E}}(E) =\tfrac{1}{\sqrt{2\pi}\, \sigma} e^{-(E-\bar{E})^2/2\sigma^2}$, $\bar{E}$ is the center of the window, $\sigma$ is the window width, and $\Z_{\sigma,\bar{E}}$ is the normalization factor.
The Gaussian filter ensemble can be considered as a coarse-grained form of the microcanonical ensemble $\DM_{\sigma, \bar{E}}\propto \delta(\H-\bar{E})$, centering around $\bar E$. In parallel, we will also show results for the Gibbs ensemble $\DM_\beta = \tfrac{1}{\Z_\beta} e^{-\beta \H}$. Working with Gaussian filter ensembles provides flexibility in exploring the structure of the energy spectrum, as one can change $\sigma$ to filter in the region of interest. For example, $\sigma$ can be the scale of the local mean level spacing, which gives the behavior of individual eigenstates. One can also pick $\sigma$ to be the width of energy shells representing clusters of closely spaced energy levels. Additionally, since $\DM_{\sigma, \bar{E}}$ is localized in energy, the Gaussian filter ensembles allow one to analyze properties of different energy shells.

Using the integral representation of the Dirac delta function, the normalized Wigner function corresponding to the state $\DM$ can then be written as
\begin{align} \label{eq:Wigner1}
W_{\DM} (\x, \p)&= \frac{1}{\Z}\int \d E \, w(E)\, \mathcal{F}[F^{}_\Weyl](\x,\p;E)\, ,
\end{align}
where
\begin{equation}\label{eq:FW_def}
    F^{}_\Weyl(\x, \p;\eta)\equiv(e^{-i\eta \H})^{}_\Weyl(\x,\p)
\end{equation}
is the Weyl symbol of the generating function $\hat F(\eta)=e^{- i\eta \H}$, and
\begin{equation}\label{eq:FFourier}
    \mathcal{F}[F^{}_\Weyl](\x,\p;E)=\int \frac{\d\eta}{2\pi} \, e^{i \eta E} F^{}_\Weyl(\x, \p;\eta)
\end{equation}
is its Fourier transform. For a general Hamiltonian, the analytic evaluation of $F^{}_\Weyl(\x,\p;\eta)$, also known as the $\star$-exponential of $\H$~\cite{Bayen1977,Sharan79PhysRevD20414}, is a formidable task and is mostly possible only for integrable systems. However, one can examine the semiclassical limit by expanding $F^{}_\Weyl$ in powers of the Planck constant $\hbar$. Since $\hbar$ is a dimensionful constant, effectively, we are expanding the Weyl symbol in powers of an effective parameter which is the ratio of $\hbar$ and a physically relevant $\hbar$-independent scale having the units of a classical action. Correspondingly, the factor $\Z$ is kept to the respective order to ensure the normalization of the phase-space integral, $\int \tfrac{d^N \x d^N \p}{(2\pi\hbar)^N}W_{\DM} (\x, \p)=1$.  The validity of the expansion can be verified by analyzing the effect of the higher order terms on physical observables.

To order $\hbar^2$, the $\star$-exponential $F^{}_\Weyl(\x,\p;\eta)$ is given by (see App.~\ref{appendix:A} for a derivation)
\begin{gather}
\begin{aligned}
F^{}_\Weyl (\x,\p;\eta)&=\mathrm{e}^{-i \eta H(\x, \p)}\Big[1-\hbar^2\Big(\tfrac{ (-i\eta)^2}{2} H_2(\x,\p) \\
& \qquad \qquad \, \, +\tfrac{(-i \eta)^3}{3} H_3(\x, \p)\Big)\Big]
+ \mathcal{O} \left(\hbar^4\right),
\end{aligned}
\label{eq:Weyl_expansion_of_eH}
\end{gather}
where $H(\x,\p)\equiv H^{}_\Weyl(\x,\p)$ is the Weyl symbol of the Hamiltonian $\H$, which we will subsequently refer to as the classical Hamiltonian
\footnote{In general, the Weyl symbol $H_W(\x,\p)$ can depend on $\hbar$, and to lowest order $H_\Weyl(\x,\p) = H(\x,\p) + \O(\hbar^2)$ for some $\hbar$-independent function $H(\x,\p)$. To reduce the complications in notation, without loss of generality, we assume that $H_\Weyl(\x,\p)$ is $\hbar$-independent in Eq.~\eqref{eq:Weyl_expansion_of_eH}.}. For conciseness, here we assume it has the form $H(\x,\p)=\p^2/(2m)+V(\x)$, where $V(\x)$ is a smooth confining potential. Then the functions associated with the $\O(\hbar^2)$ correction in Eq.~\eqref{eq:Weyl_expansion_of_eH} are
\begin{equation}\label{eq:H2_H3}
\begin{split}
H_2 (\x) &= \frac{1}{4m}\nabla^2 V(\x)  \,,\\
H_3 (\x,\p) &= \frac{1}{8m} \left|\nabla V (\x)\right|^2 + \frac{1}{8m^2} \sum_{i,j=1}^N p_ip_j \frac{\partial^2 V}{\partial x_i \partial x_j}, \,
\end{split}
\end{equation}
with no $\p$-dependence in the function $H_2$.
Plugging Eq.~\eqref{eq:Weyl_expansion_of_eH} into Eq.~\eqref{eq:Wigner1} and assuming that the distribution function $w(E)$ and all its derivatives vanish at the integration boundaries, we obtain the Wigner function up to $\O(\hbar^2)$,
\begin{equation}\label{eq:W_order_2}
\begin{split}
W_{\DM}(\x, \p) = \frac{1}{\mathcal Z^{(2)}}\Big\{w(H)&-\hbar^2\Big[\tfrac12 H_2 w''(H)\\
&+\tfrac13 H_3 w'''(H)\Big]+\O(\hbar^4)\Big\} \, ,
\end{split}
\end{equation}
where $w''(H)$ and $w'''(H)$ are the second and third order derivatives of $w(E)$ evaluated at $E=H(\x,\p)$, respectively.
The corresponding partition function that normalizes $W_{\DM}(\x, \p)$, upon rewriting the phase-space integral in term of an integral in energy, is given by
\begin{equation}\label{eq:Z_order_2}
\begin{split}
\mathcal Z^{(2)}
&= \int \frac{\V(E)\d E}{(2\pi\hbar)^N} \Big[ w(E) - \hbar^2 \Big(\tfrac12 {H}_2^\mc (E) w''(E) \\
&\qquad\qquad\qquad+ \tfrac13 {H}_3^\mc(E) w'''(E)\Big)+\O(\hbar^4)\Big]\,,
\end{split}
\end{equation}
where
\begin{equation}
\V(E)\equiv\int \d^N\x \,\d^N\p \,\delta[E-H(\x,\p)]
\end{equation}
is the volume of the microcanonical shell of energy $E$ or, equivalently, the (appropriately smoothened) density of states at energy $E$, and
\begin{equation}
    {G}^\mc(E)\equiv  \frac{1}{\V(E)}\int \d^N\x\,\d^N\p \,G(\x,\p)\delta[E-H(\x,\p)]
\end{equation}
is the average over the corresponding energy shell for any phase-space function $G(\x,\p)$. One can think of the $\mathcal{O}(\hbar^2)$ term in Eq.~\eqref{eq:Z_order_2} as the first quantum correction to the classical expectation value given by the zeroth-order one, which reproduces the expected classical result. Given this approximation for the Wigner function, we can evaluate the expectation value $\langle\hat O\rangle_{\DM}$ in Eq.~\eqref{eq:A_expectation_PS} for a diagonal ensemble up to $\O(\hbar^2)$,
\begin{widetext}
\begin{equation}\label{eq:A_expectation_2}
\begin{split}
\langle \hat O\rangle_{\DM} &=\frac{1}{\mathcal Z^{(2)}}\int \frac{\V(E)\d E}{(2\pi\hbar)^N} \left\{O_W^\mc(E) w(E) - \hbar^2 \left[\frac{1}{2} (O_\Weyl H_2)^\mc_E w''(E) + \frac{1}{3} (O_\Weyl H_3)^\mc_E w'''(E)\right] + \O(\hbar^4)\right\},\\
&\approx  \frac{1}{\mathcal Z^{(2)}}\int \frac{\V(E)\d E}{(2\pi\hbar)^N} w(E)\left\{ O_W^\mc(E)  - \hbar^2 \left[\frac{1}{2} \frac{D^2(O_\Weyl H_2)^\mc_E}{D E^2}  - \frac{1}{3} \frac{D^3(O_\Weyl H_3)^\mc_E}{D E^3}\right] + \O(\hbar^4)\right\}\,,
\end{split}
\end{equation}
\end{widetext}
where the full derivative is defined via
\begin{equation}\label{eq:full_derivative}
    \frac{DG^\mc_E}{DE}\equiv  \frac{1}{\V(E)}\frac{\d(\V(E) G^\mc_E)}{\d E}=\frac{\d G^\mc_E}{\d E}+\beta ^\mc_EG^\mc_E\,,
\end{equation}
with $\beta^\mc_E = \frac{1}{\V(E)}\frac{\d \V(E)}{\d E}$ the microcanonical inverse temperature and $G^\mc_E\equiv G^\mc(E)$.

The higher order terms in $\hbar^2$ in the expansion of the generating function can be derived in a similar fashion, but the analytical expressions become very involved for a generic system. Yet they retain the general structure, containing increasingly higher order derivatives of the Hamiltonian.
As discussed in Sec.~\ref{sec:nonperturbative_corrections} for the case of the Gaussian filter ensemble, in generic chaotic systems with a finite number of degrees of freedom the expansion does not converge for arbitrarily small values of $\sigma$. However, for large enough $\sigma$, this semiclassical perturbation theory becomes accurate as the coarse-grained smooth function $w^G_{\sigma, \bar E}(E)$ effectively averages out noise coming from chaotic fluctuations of individual eigenstates. In this sense, one can say that the Gaussian window regularizes the diverging series expansions. In systems with many degrees of freedom satisfying ETH, chaotic fluctuations are suppressed by an extensive power of $\hbar$ and become negligible even when $\sigma$ becomes of the order of the level spacing.

With the general formalism, we can establish the relation between different ensembles. For example, for the Gibbs weight $w_\beta(E)=e^{-\beta E}$, Eq.~\eqref{eq:W_order_2} reduces to the well-known Wigner--Kirkwood expansion~\cite{Wigner1932, Kirkwood1933}. This expansion is related to the Gaussian filter ensemble via $\Z(\beta) = e^{-\beta^2 \sigma^2/2} \mathcal{L}_\beta [\Z_\sigma(\bar{E})]$.
Here $\mathcal{L}_\beta[f]=\int_{-\infty}^{\infty}d\bar E\,e^{-\beta\bar E}f(\bar E)$ denotes the Laplace transform.
This relation holds order by order in the $\hbar$-expansion, and will be used to consistently map between ensembles in the subsequent analysis.

Note that while we focus on density operators that are functions of the Hamiltonian, the formalism can be extended to density operators depending on additional mutually commuting conserved quantities (see App.~\ref{appendix:conservation_laws}), such as particle number or magnetization. We demonstrate one such extension of the formalism in Sec.~\ref{sec:BH} in the context of the Bose--Hubbard model.

\subsection{Generalized Bohr--Sommerfeld quantization and Weyl's law}
Using these results, one can develop a similar expansion in powers of $\hbar^2$ to energy levels themselves by going beyond the Bohr--Sommerfeld quantization. First, consider a particle in a one-dimensional potential $V(\hat x; \lambda)$ that depends smoothly on a parameter $\lambda$.
The Bohr--Sommerfeld condition quantizes the abbreviated action which, for the $n^\text{th}$ eigenstate of the Hamiltonian of such a particle, can be written as
\begin{equation}
\label{eq:S_n_def}
    \mathcal S_n(\lambda) = 2\int_{a_n(\lambda)}^{b_n(\lambda)}\sqrt{2m[E_n(\lambda) - V(x;\lambda)]}\d x\,,
\end{equation}
where $a_n(\lambda)$, $b_n(\lambda)$ are the classical turning points, and $E_n(\lambda)$ is the exact and unknown eigenenergy, which we want to determine. Differentiating this equation with respect to $\lambda$ and using the Hellmann--Feynman theorem, $dE_n/d\lambda=\langle \partial_\lambda \hat H\rangle_n$, we obtain
\begin{equation}\label{eq:dS/dlambda}
    \frac{\d \mathcal S_n}{\d \lambda} = \V(E_n;\lambda)\left[\left<\frac{\partial V(x;\lambda)}{\partial \lambda}\right>_n - \left(\frac{\partial V(x;\lambda)}{\partial \lambda}\right)^\mc\right]\,.
\end{equation}
The right-hand side is the difference between the expectation value of $\partial_\lambda V$ in a quantum eigenstate and its expectation value in a classical microcanonical ensemble at the same energy, which agree in the classical limit.
It hence follows from Eq.~\eqref{eq:A_expectation_2} that, for a smooth potential, the right-hand side scales as $\O(\hbar^2)$.
Thus the abbreviated action is invariant under smooth deformations up to corrections of order $\hbar^2$.

In particular, any smooth 1D potential with single-well topology and no hard boundaries is adiabatically connected to the harmonic oscillator, which has
\begin{equation}\label{eq:Sn_soft_0}
    \mathcal S_n = 2\pi \hbar \left(n-\frac{1}{2}\right)\qquad n = 1,2,\dots.
\end{equation}
Hence we conclude that $\mathcal S_n = 2\pi \hbar \left(n-\frac{1}{2}\right)+\O(\hbar^2)$ for all such potentials. This statement is of course nothing but the Bohr--Sommerfeld quantization. It also follows from this quantization rule, together with the observation that $\V(E)=\mathcal{S}'(E)\equiv \T(E)$ is the period of the classical motion, that the energy spacing $\Delta E_n \equiv E_{n+1}-E_n \approx 2 \pi \hbar / T(E)$, consistent with Eq.~\eqref{eq:Z_order_2}.

The Wigner--Weyl formalism thus allows one to get these results without solving the Schr\"odinger equation. Likewise a one-dimensional potential confined by two hard boundaries is adiabatically connected to the infinite square well, for which $\mathcal S_n = 2\pi \hbar n$, and potentials with one hard boundary are connected to a potential which is harmonic for $x>0$ and has a hard wall at $x=0$, for which $\mathcal S_n = 2\pi \hbar \left(n-\frac{1}{4}\right)$. These results return the known corrections on the Bohr--Sommerfeld quantization conditions in the presence of hard boundaries (through the so-called Maslov index~\cite{Keller1958, Keller1960, MaslovFedoriuk1981}).

Using Eqs.~\eqref{eq:Z_order_2} and~\eqref{eq:A_expectation_2}, we find the next $\hbar^2$ correction to the Bohr--Sommerfeld rule Eq.~\eqref{eq:Sn_soft_0} (see App.~\ref{appendix:BS_corrections})
\begin{align}\label{eq:Sn_soft_2}
    \mathcal S_n &= 2\pi \hbar \left(n-\frac{1}{2}\right)+\frac{\hbar^2\V(E)}{24m}\left.\frac{D (V'')^\mc_E}{DE}\right|_{E = E_n},
\end{align}
where
\begin{align}
{(V'')^\mc_E}&=\frac{1}{\V(E)}\iint dx\,dp\, V''(x)\delta[E-H(x,p)]\nonumber\\
    &=\frac{\sqrt{2m}}{\V(E)}\int_{a(E)}^{b(E)}
    \frac{V''(x)\,dx}{\sqrt{E-V(x)}}.
\end{align}
These results agree with those available in the literature~\cite{Cargo2005BohrSommerfeldMoyal,ColindeVerdiere2005}. Expanding $E_n=E_n^\text{WKB}+\delta E_n$, where $\delta E_n\sim \hbar^2$ and $E_n^\text{WKB}$ is the Bohr--Sommerfeld energy, and using that $d\mathcal S(E)/dE=\V(E)$, we obtain
\begin{equation}
\label{eq:delta_E_n_WKB}
    \delta E_n=\left.\left(\frac{\hbar^2}{24m }\frac{D (V'')^\mc_E}{D E}\right)\right|_{E = E_n}+\O(\hbar^4)
\end{equation}
This expression directly gives the corrections to the energy level splitting $\Delta E_n \equiv E_{n+1}-E_n$, and hence to the density of states in Eq.~\eqref{eq:Z_order_2}.

Although the derivation above was carried out in one dimension, an analogous argument applies to the integrated density of states in higher-dimensional systems if we replace the abbreviated action in Eq.~\eqref{eq:Sn_soft_2} with the phase-space volume, which serves as a higher-dimensional adiabatic invariant:
\begin{align}
     \mathcal S(E_n;\lambda)& = \frac{1}{(2\pi \hbar)^N}\int_{E_{\min}}^{E_n}\V(E;\lambda)\d E\nonumber\\
     &=\int \frac{d^N\x \, d^N\p}{(2\pi \hbar)^N}\Theta(E_n-H(\vec x,\vec p;\lambda))
\end{align}
Using the same arguments leading to approximate independence of $\mathcal S(E_n;\lambda)$ on $\lambda$ we recover the well-known result for the mean level spacing $E_{n+1}-E_n\approx (2\pi\hbar)^N/{\V(E_n)}$~\cite{brack2003semiclassical,Haakebook2018}. Eq.~\eqref{eq:Sn_soft_2} can be further used to correct this expression and hence to correct the density of states. However, one should use some caution in higher-dimensional systems. As discussed later in Sec.~\ref{sec:periodic_orbits}, periodic orbits lead to non-perturbative contributions to the DOS. Thus, while $\mathcal S(E)$ gives an estimate of the number of levels below $E$, there is a non-perturbative contribution that is not captured by the perturbative expansion and that controls the microscopic Berry--Tabor/Wigner--Dyson fluctuations of the level statistics. For integrable systems, the energy level splitting can be arbitrarily small and nonanalytic in $\hbar$. For chaotic systems, there is no smooth adiabatic connection of the adiabatic invariant to a regular solvable/integrable limit because of the emergence of infinite-period orbits leading to the divergence of $\hbar^2$ corrections. More fundamentally, even for an integrable system, a single scalar invariant $\mathcal S(E)$ is only a counting function and not the full set of vector actions needed to locate individual states. The Einstein--Brillouin--Keller (EBK) quantization improves upon Bohr--Sommerfeld by providing a vector quantization rule that incorporates topological phase shifts~\cite{Einstein1917, Brillouin1926, Keller1958, Keller1960}. As we elaborate below, for few-particle systems with intermediate phase-space dimensions one should abandon the goal of analyzing individual eigenstates and instead focus on narrow microcanonical distributions. Then the machinery developed here can be used to find a systematic $\hbar$-expansion for both observables and the density of states. We note that in experiments, preparing systems in individual eigenstates of chaotic systems is also usually impossible.

\section{Integrable regime: single particle in 1D}\label{sec:1d}
Our first and simplest example is the harmonic oscillator, $V(x) = m\omega_0^2x^2/2$. Here we have
\begin{equation}
    \V(E) =  \frac{2\pi}{\omega_0} ,\quad H_2 = \frac{\omega_0^2}{4},\quad H_3 = \frac{\omega_0^2}{4}H(x,p).
\end{equation}
From Eq.~\eqref{eq:Sn_soft_2}, there is no $\O(\hbar^2)$ correction to the Bohr--Sommerfeld quantization
or to the smooth density of states, $\bar g(E)=\frac{\V(E)}{2\pi\hbar}
=\frac{1}{\hbar\omega_0}.$

Consider the observables $\hat x^2$ and $\hat x^4$. Using Eq.~\eqref{eq:A_expectation_2}, there is no $\O(\hbar^2)$ correction to $\bra{\psi_n} \hat x^2\ket{\psi_n}= E_n/(m\omega_0^2)$, which is simply the zeroth-order (microcanonical) expectation. We also have
\begin{equation}
    \bra{\psi_n} \hat x^4\ket{\psi_n} = \frac{3E_n^2}{2m^2\omega_0^4}+\frac{3\hbar^2}{8m^2\omega_0^2}.
\end{equation}
These expressions return the exact results, and there are no corrections of higher order in $\hbar$.

Our next example is the quartic potential, $V(x)=Ax^4$, for which no analytical results are available for the energy eigenstates. Computing the energy derivative of the abbreviated action Eq.~\eqref{eq:S_n_def} and using Eq.~\eqref{eq:H2_H3} we obtain
\begin{equation}
\begin{split}
    \V(E)&=
    \frac{\sqrt{2\pi m}}{2A^{1/4}E^{1/4}}
    \frac{\Gamma\!\left(\frac14\right)}
         {\Gamma\!\left(\frac34\right)},\\
    H_2&=\frac{3A}{m}x^2,
    \quad
    H_3=\frac{2A^2}{m}x^6+\frac{3A}{2m^2}p^2x^2 .
\end{split}
\end{equation}
Using the scaling $x^2\sim \sqrt{E/A}$ we then find from these expressions that $H_2\sim \frac{\sqrt{AE}}{m}$ and $H_3\sim \frac{\sqrt A E^{\frac 32}}{m}$. For $O=x^2$, this gives $(O H_2)^\mc_E\sim \tfrac{E}{m}$ and $(O H_3)^\mc_E\sim \tfrac{E^2}{m}$. From Eq.~\eqref{eq:A_expectation_2} we then see that the relative $\O(\hbar^2)$ correction is controlled by the dimensionless parameter
\begin{equation}
\epsilon_E=\frac{\hbar^2\sqrt A}{mE^{3/2}}.
\end{equation}
The same parameter controls the relative correction to the Bohr--Sommerfeld energies. Consequently, the errors before and after including the $\O(\hbar^2)$ correction scale as $E^{-3/2}$ and $E^{-3}$, respectively. These scaling relations also follow from the fact that $E_n\sim n^{4/3}$ for $n\gg 1$, and that scaling in $\hbar$ is equivalent to scaling in $n^{-1}$ as the classical action is proportional to $\hbar n$ (Eq.~\eqref{eq:Sn_soft_0}). Explicitly evaluating the integrals in Eq.~\eqref{eq:delta_E_n_WKB} yields
\begin{equation}
E_n^{(2)}=E_n^{\mathrm{WKB}}+\frac{\hbar^2\sqrt{A}}{2m\sqrt{E_n^{\mathrm{WKB}}}}\frac{\Gamma^2\!\left(\frac{3}{4}\right)}{\Gamma^2\!\left(\frac{1}{4}\right)}+\O(\hbar^4)\,.
\end{equation}

\begin{figure*}
    \centering
\includegraphics[width=\textwidth]{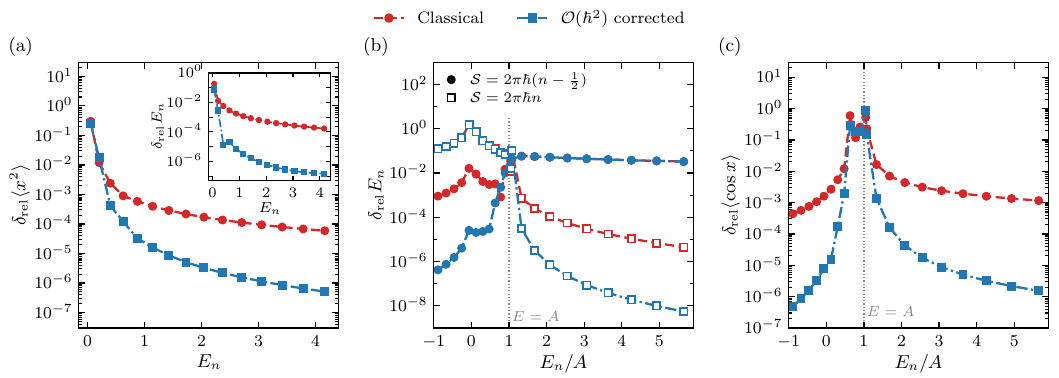}
    \caption{Relative errors of the classical and corrected results for single-particle potentials in 1D, with respect to exact diagonalization. (a) $\delta_{\rm rel}\langle x^2\rangle$ for $V(x)=Ax^4$. Inset: $\delta_{\rm rel}E_n$ for the Bohr--Sommerfeld energies. (b) $\delta_{\rm rel}E_n$ for $V(x)=-A\cos x$ with the quantization conditions $\mathcal S=2\pi\hbar(n-1/2)$ (dots) and $\mathcal S=2\pi\hbar n$ (squares). The dotted line marks the separatrix $E=A$. (c) $\delta_{\rm rel}\langle \cos x\rangle$ for $V(x)=-A\cos x$. For $E>A$ the exact values in (b) and (c) are the doublet averages defined in the text. $A = 1$, $\hbar = 1$, $m=20$.}
    \label{fig:1d_error}
\end{figure*}

In FIG.~\ref{fig:1d_error}(a), we compare the relative errors in $\langle x^2\rangle$ and the Bohr--Sommerfeld energy levels with and without $\O(\hbar^2)$ correction. Here and below, the relative error of a quantity $Q$ with respect to its value $Q_{\rm ex}$ obtained from exact diagonalization is defined as $\delta_{\rm rel}Q = |Q-Q_{\rm ex}|/|Q_{\rm ex}|$. We observe the expected asymptotic scaling of the errors as
\begin{equation}
    \epsilon_E\sim \frac{\hbar^2}{E_n^{\frac 32}}, \qquad \epsilon_E^2\sim \frac{\hbar^4}{E_n^{3}}.
\end{equation}

As a last 1D example, we consider the periodic cosine potential $V(x)=-A\cos x$. Then
\begin{equation}
\V(E)=
\begin{cases}
4\sqrt{\dfrac{m}{A}}\, \mathcal K\!\left(\sqrt{\dfrac{E+A}{2A}}\right),
& -A<E<A,\\[10pt]
4\sqrt{\dfrac{2m}{E+A}}\, \mathcal K\!\left(\sqrt{\dfrac{2A}{E+A}}\right)\,,
& E>A,
\end{cases}
\end{equation}
where $\mathcal K(x)$ is the complete elliptic integral of the first kind and
\begin{equation}
    H_2=\frac{A}{4m}\cos x,\quad
    H_3=\frac{A^2}{8m}\sin^2x+\frac{A}{8m^2}p^2\cos x\, .
\end{equation}
The exact results are obtained by numerically solving the Schr\"odinger equation with periodic boundary condition (PBC) within $[-\pi,\pi)$. This Hamiltonian describes, for example, a pendulum or an unbiased Josephson junction. The classical dynamics changes character at the separatrix $E=A$: for $-A<E<A$, the motion is librational and the system is locally equivalent to a particle in a single well; for $E>A$, the motion is rotational and the system is adiabatically connected to a free rotor. Correspondingly, the appropriate leading semiclassical quantization condition crosses over from $\mathcal S(E_n)=2\pi\hbar(n-1/2)$ in the librational regime to $\mathcal S(E_n)=2\pi\hbar n$ in the rotational regime.

The high-energy rotational regime also has a simple asymptotic scaling. For $E\gg A$, $\V(E)\sim E^{-1/2}$ and $\langle\cos x\rangle^\mc_E\simeq-A/(4E)$, while $\langle\cos^2x\rangle^\mc_E,\ \langle\sin^2x\rangle^\mc_E\to 1/2$. For $O=\cos x$ the combination entering Eq.~\eqref{eq:A_expectation_2} simplifies, since $OV''-O'V'=A$ is constant on the ring, and together with Eq.~\eqref{eq:Sn_soft_2} we find
\[
    \frac{\Delta E^{(2)}}{E}\sim
\frac{\hbar^2A^2}{mE^3},
\qquad
\Delta^{(2)}\langle \cos x\rangle\simeq
-\frac{\hbar^2A}{32\,mE^2}.
\]
Because $\langle\cos x\rangle^\mc_E$ itself decays as $A/E$, the relative $\O(\hbar^2)$ correction to the observable is $\hbar^2/(8mE)$, and each additional even order introduces another factor $\hbar^2/(mE)$. Thus the energy errors scale as $E^{-3}$ and $E^{-4}$ before and after the correction, while the corresponding relative errors in $\langle\cos x\rangle$ scale as $E^{-1}$ and $E^{-2}$. As a consistency check, second-order perturbation theory about the free-rotor states gives $\langle\cos x\rangle_n=-A/\!\left(4E_n-\hbar^2/2m\right)+\O(A^3)$, whose expansion in $\hbar^2$ reproduces both the classical asymptote and the correction above.

The results are shown in FIG.~\ref{fig:1d_error}(b,c). Away from the separatrix, the $\hbar$-expansion works well on both sides. The $\O(\hbar^2)$ correction to the Bohr--Sommerfeld rule significantly improves the energy levels, provided that the correct quantization condition is applied to each regime. The $\O(\hbar^2)$ correction to the Wigner--Weyl estimate of $\langle \cos x\rangle$ also improves the errors consistently. Near the separatrix, however, both quantization conditions give large errors in energy levels, and the same deterioration is seen in the Wigner--Weyl prediction for $\langle \cos x\rangle$. This behavior is expected: the classical period (or $\V(E)$) diverges at $E=A$, making the local $\hbar^2$ expansion nonuniform and the exact quantum problem non-perturbative. On the librational side this is associated with tunneling through the barrier, while on the rotational side this is associated with over-barrier reflection. These effects are controlled by $e^{-\mathcal S_\text{tun}(E)/\hbar}$ on the librational side, where $\mathcal S_\text{tun}$ is defined as the integral of $\sqrt{2m[V(x)-E]}$ over the classically forbidden region, and $e^{-\mathcal S_\text{ref}(E)/\hbar}$ on the rotational side, where $\mathcal S_\text{ref}(E)$ is the complex barrier action~\cite{berry1972semiclassical}
\begin{equation}
    \mathcal S_\text{ref}(E)=\left| \int_{-i\mu}^{i\mu}dz\sqrt{2m(E-A\cos z)}\right|,
\end{equation}
with $\mu\equiv \operatorname{arcosh}\frac{E}{A}$.
Such non-perturbative contributions are therefore not captured by the perturbative Wigner--Weyl or Bohr--Sommerfeld corrections.

There is an additional subtlety in comparing the rotational regime with exact diagonalization. For $E>A$, the classical energy shell consists of two disconnected components with $p_\pm(x)=\pm \sqrt{2m(E+A\cos x)}$, corresponding to clockwise and counter-clockwise rotations. The two branches are degenerate to all orders in $\hbar$, and over-barrier reflection splits each rotational level into a doublet $E_{n,\pm}=\bar E_n\pm|\Delta_n|$ with exponentially small $|\Delta_n|\sim e^{-\mathcal S_\text{ref}(E_n)/\hbar}$. Within our approach the weight function $w(E)$ is smooth and $\hbar$ independent, so it cannot resolve the two members of a doublet and must weight them equally. We therefore compare the Bohr--Sommerfeld energies for $E>A$ with the doublet mean $(E_{n,+}+E_{n,-})/2$ and the Wigner--Weyl prediction with the doublet average $(\langle \cos x\rangle_++\langle \cos x\rangle_-)/2$, as done in FIG.~\ref{fig:1d_error}(b,c). These identifications are accurate up to residuals that are non-perturbative in $\hbar$~\cite{dunne2016wkbresurgence}.

\begin{figure*}[t!]
    \centering
    \includegraphics[width = \linewidth]{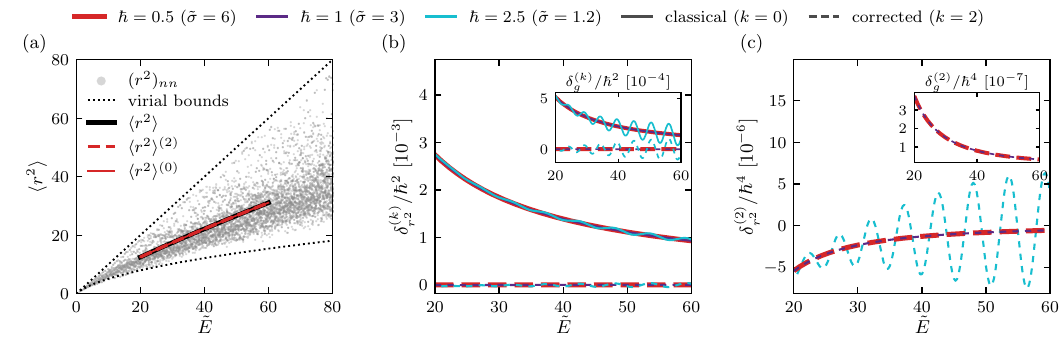}
    \caption{Classical and corrected results for the 2D anharmonic oscillator in the near-ergodic regime. Solid lines show classical ($k=0$) and dashed lines corrected ($k=2$) results. (a) Diagonal entries $(r^2)_{nn}$ and Gaussian filter ensemble average $\langle r^2\rangle(E_0)$ from exact diagonalization at $\hbar=0.5$, compared with the classical and corrected ensemble expectations $\langle r^2\rangle^{(0)}(E_0)$ and $\langle r^2\rangle^{(2)}(E_0)$, which are indistinguishable at this scale. (b) Relative errors $\delta^{(k)}_{r^2}\equiv(\langle r^2\rangle^{(k)} - \langle r^2\rangle)/\langle r^2\rangle$ scaled by $\hbar^{2}$. Inset: the same for the DOS, $\delta^{(k)}_{g}$. (c) $\delta^{(2)}_{r^2}$ and $\delta^{(2)}_{g}$ (inset) divided by $\hbar^{4}$. The inset omits $\hbar=2.5$, which falls outside the plotted range. We choose units $m=\omega_0=\varepsilon=1$, in which $\hbar=\tilde\varepsilon$ and $E=\tilde E$. The window width is $\sigma=3$ for all $\hbar$, i.e.\ $\tilde\sigma=6,\,3,\,1.2$ for $\hbar=0.5,\,1,\,2.5$. Ensemble averages are shown for $20\le\tilde E\le60$.}
    \label{fig:error_comparison_2d}
\end{figure*}

A useful comparison is provided by the P\"oschl--Teller potential, which has a similar divergence of the classical period near the top of the well but has a single well, so that tunneling is absent and the bound-state energies carry no non-perturbative corrections. We present this comparison in App.~\ref{appendix:poschl_teller}, where the errors grow near the separatrix-like region but the $\O(\hbar^2)$ corrections remain effective.

In summary, in 1D potentials with a single-well topology, $\O(\hbar^2)$ corrections to semiclassical approximations are highly effective because a microcanonical ensemble consists of a single energy level, which maps to the scalar action in a well-defined way. The results thus generalize trivially to stationary ensembles. If the width of the ensemble $\sigma$ is much greater than the level spacing one can further replace the sum over discrete energies by an integral: $\sum_n w(E_n)O_n\to \int\d E w(E)O(E)$.

\section{Chaotic regime: \texorpdfstring{$N=2$}{N=2} anharmonic oscillator} \label{sec:2d}

The first test with a chaotic classical limit is the two-dimensional anharmonic oscillator with an $x^2y^2$ coupling,
\begin{equation}\label{eq:anharmonic_2d_hamiltonian}
    V(x,y) = \frac{1}{2}m\omega_0^2(x^2+y^2)+ \frac{\varepsilon}{4}x^2 y^2.
\end{equation}
Classically, this system is known to exhibit chaotic behavior~\cite{PullenEdmond1981, Meyer1986, VorobyevZaslavsky1987, ElyutinKorolev1989}. However, as in many two-degree-of-freedom Hamiltonian systems, the classical phase space is generally mixed: chaotic regions may coexist with regular islands, so the dynamics need not be globally chaotic at a given energy. The islands of stability remain even at large nonlinearity. In particular, small perturbations to the harmonic axial orbits (i.e., along $x=0$ or $y=0$) satisfy Mathieu's equation. These orbits alternate between stable and unstable regimes as the effective nonlinearity is varied~\cite{Jordan2007}. The single classical control parameter is the dimensionless nonlinearity $\tilde E\equiv \varepsilon E/(m^2\omega_0^4)$, the ratio of the quartic to the harmonic energy at energy $E$. Small $\tilde E$ is near-integrable and large $\tilde E$ near-ergodic.
As we show below, the expansion works for a chaotic system just as it does for an integrable one, with the error of the classical result scaling as $\hbar^2$ and the error of the corrected result as $\hbar^4$, in both the near-integrable and the near-ergodic regime. We additionally note that the expansion requires neither ergodicity nor eigenstate thermalization, and this system has neither in the usual sense.

We compute the DOS $g(E)$ and the observable $\langle r^2\rangle\equiv \langle x^2\rangle + \langle y^2\rangle$, the mean squared distance from the origin. The correction functions and their microcanonical averages reduce to one-dimensional integrals and can be evaluated efficiently.
Besides $\tilde E$ we use the dimensionless anharmonicity $\tilde\varepsilon  \equiv \varepsilon\hbar/(m^2\omega_0^3)$, which is the nonlinearity at the energy of one quantum $\hbar\omega_0$; the window width $\tilde\sigma  \equiv \sigma/(\hbar\omega_0)$ in units of the harmonic level spacing; the abbreviated action $\tilde S \equiv S/\hbar$; and the classical period $\tilde \T \equiv \omega_0 \T= \tilde \varepsilon \partial \tilde S/\partial \tilde E$.

We first focus on the regime in which the phase space is near-ergodic, $\tilde E\sim 40$, with Gaussian filter ensembles of fixed width $\sigma = 3m^2\omega_0^4/\varepsilon$, i.e.\ $\tilde\sigma = 3/\tilde\varepsilon$, so that the window contains more levels as $\hbar$ decreases. As will be explained in Sec.~\ref{sec:nonperturbative_corrections}, the minimum applicable window width for few-body systems is given by $\tilde\sigma \gtrsim 1/\tilde \T_{\min}$, where $\tilde \T_{\min}$ is the dimensionless period of the shortest classical periodic orbit. For the 2D anharmonic oscillator within the energy range studied, this minimum period is $\tilde \T_{\min} \simeq 0.4\times2\pi$.

On the scale of FIG.~\ref{fig:error_comparison_2d}(a), both the classical and the corrected ensemble expectations of $\langle r^2\rangle$ lie on the exact curve, while the individual eigenstates do not. The generalized virial theorem $2\langle K \rangle = m\omega_0^2\langle r^2 \rangle + \varepsilon\langle x^2y^2 \rangle$, with $K$ the kinetic energy, bounds $\langle r^2 \rangle$ through $0 \leq \langle x^2y^2 \rangle \leq \langle r^4 \rangle/4$, with the two limits corresponding to a potential energy dominated by the harmonic or by the anharmonic term. The diagonal elements $(r^2)_{nn}$ scatter across the full range between these bounds. This small system shows no sign of eigenstate thermalization, and no single eigenstate resembles the ensemble. The expansion is unaffected, however, because it addresses the ensemble average, which is smooth even when the eigenstates that compose it are not.

The different scalings with powers of $\hbar$ can still be observed. Scaled by $\hbar^{2}$, the errors of the classical results for $\langle r^2\rangle$ and $g$ collapse onto a single curve, up to small fluctuations at the largest $\hbar$, so the leading error is $\O(\hbar^2)$. Including the $\O(\hbar^2)$ correction reduces this error drastically [FIG.~\ref{fig:error_comparison_2d}(b)]. Scaled by $\hbar^4$, the errors of the corrected results for the two smaller values of $\hbar$ collapse in turn [FIG.~\ref{fig:error_comparison_2d}(c)], so the residual is the next term of the expansion, $\O(\hbar^4)$. At $\hbar=2.5$ the corrected errors fluctuate strongly about this curve, and the fluctuations are gone at $\hbar=1$, showing that the results converge as $\hbar$ decreases at fixed $\sigma$. We return to the origin of these fluctuations in Sec.~\ref{sec:periodic_orbits}.

The near-integrable regime behaves the same way. We checked that for $2\lesssim\tilde E\lesssim 3$, $4\times 10^{-2}\le\hbar\le 10^{-1}$, and $\tilde\sigma = 1.5$, the classical error of the DOS again collapses when scaled by $\hbar^2$ and the corrected error when scaled by $\hbar^4$. The method therefore applies in both the near-integrable and the chaotic regime.

\section{General \texorpdfstring{$N$}{N}-mode systems}\label{sec:nd}

For many-body systems, exact results for highly excited states are generally not available, either analytically or numerically. This limitation is particularly severe for systems with unbounded local Hilbert spaces, such as oscillator or bosonic chains. The $\hbar$-expansion avoids the direct construction of the quantum Hilbert space and reduces the computation of leading quantum corrections to classical phase-space averages. In this section, we examine the effects of $\hbar$ corrections on the equilibrium structure of nonlinear oscillator chains, focusing on the FPUT chain and the Bose--Hubbard chain.

\subsection{Fermi--Pasta--Ulam--Tsingou chain}\label{sec:fput}

\subsubsection{Model and method}

We study the $\beta$-FPUT chain
\begin{equation}\label{eq:H_FPUT}
 H = \sum_{i=1}^{N}\Big[\frac{p_i^2}{2}+v(r_i)\Big],\qquad v(r)=\frac{r^2}{2}+\frac{\beta}{4}r^4 ,
\end{equation}
where $r_i=x_{i+1}-x_i$ are the bond extensions and we assume the periodic boundary condition $x_{N+1}\equiv x_1$. The particle mass and the harmonic frequency are set to one. A useful property of Eq.~\eqref{eq:H_FPUT} is its scale invariance. The rescaling $(\x,\p)\to\lambda(\x,\p)$ maps the parameters as $(\beta,\hbar,E)\to(\beta\lambda^2, \hbar/\lambda^2, E/\lambda^2)$, so the physics depends only on the two combinations $\beta E$ and $\beta\hbar$. Classically the interaction strength is therefore controlled by the energy alone.

The observables we follow are the energies of the harmonic normal modes. With
\begin{equation}
 \binom{X_k}{P_k}=\frac{1}{\sqrt N}\sum_{n=1}^{N}\binom{x_n}{p_n} \e^{2\pi i k n/N},\quad \omega_k = 2\left|\sin\frac{\pi k}{N}\right|,
\end{equation}
we define
\begin{equation}\label{eq:fput_Ek}
 E_k = T_k + U_k,\qquad T_k=\tfrac12|P_k|^2,\quad U_k=\tfrac12\omega_k^2|X_k|^2 .
\end{equation}
For the harmonic chain ($\beta=0$), the $E_k$ are the energies of the $N-1$ independent phonons. For $\beta>0$ they remain well-defined observables that measure how energy is distributed among length scales, and
\begin{equation}\label{eq:fput_sumrule}
 \sum_{k} E_k + V_{\rm nl} = H,
\end{equation}
where $V_{\rm nl}=\frac{\beta}{4}\sum_i r_i^4$ is the nonlinear contribution to the total energy. The kinetic and potential contributions $T_k$ and $U_k$ carry independent information and we keep track of them separately.

We work in the center-of-mass frame, which excludes the zero mode. All phase-space averages below carry the constraints $\delta(X_0)\delta(P_0)$. In particular, for $G\equiv G( {\bf x}, {\bf p})$
\begin{equation}\label{eq:MC_FPUT}
 G^\mc(E)=\frac{1}{\V(E)}\!\int\!\d^N\x\,\d^N\p\; \delta(X_0)\,\delta(P_0)\,G\,\delta[E-H],
\end{equation}
with $\V(E)$ given by the same integral for $G=1$. We take the ensemble $w(\H)$ in the limit $w(E)\to\delta(E-\bar E)$, that is, the microcanonical ensemble at energy $\bar E$. The quantum references below are evaluated in Gaussian filter ensembles that are narrow on classical scales (App.~\ref{appendix:FPUT_numerics}); for ergodic chains the results also describe individual eigenstates (Sec.~\ref{sec:nonperturbative_corrections}).
In this limit Eq.~\eqref{eq:A_expectation_2} reduces to a correction $\Delta\langle\hat O\rangle \equiv \langle\hat O\rangle-O_\Weyl^\mc(\bar E)$ given by
\begin{align}\label{eq:fput_delta}
 \Delta\langle \hat O\rangle &= -\hbar^2\Bigg[\frac12\,\frac{D^2\mathcal G_2}{DE^2} - \frac13\,\frac{D^3\mathcal G_3}{DE^3}\Bigg]_{E=\bar E} + \O(\hbar^4), \nonumber\\
 \mathcal G_n(E) &\equiv (O_\Weyl H_n)^\mc(E) - O_\Weyl^\mc(\bar E)\,H_n^\mc(E).
\end{align}
The subtraction in $\mathcal G_n$ comes from the normalization $\mathcal Z$, which carries its own correction of the same order; this is why the observable is evaluated at the fixed energy $\bar E$ while $H_n$ is evaluated at the running energy $E$. For a wider ensemble, with $w(E)$ smooth on classical scales, the same ingredients are simply averaged over the energy window with the weight $w(E)\V(E)$, as in Eq.~\eqref{eq:A_expectation_2}.

The ingredients of Eq.~\eqref{eq:fput_delta} are explicit for this model,
\begin{align}\label{eq:fput_H2H3}
H_2 &= \tfrac12\sum_i v''(r_i), \\[2pt]
H_3 &= \tfrac18\sum_i \Bigl\{ [v'(r_{i-1})-v'(r_i)]^2 + v''(r_i)(p_{i+1}-p_i)^2 \Bigr\},\nonumber
\end{align}
so that $H_2$ measures the total curvature of the springs, while $H_3$ combines the squared force imbalance on each particle with a momentum-weighted curvature. Every quantity on the right-hand side of Eq.~\eqref{eq:fput_delta} is classical. We evaluate the microcanonical averages $O_\Weyl^\mc$, $(O_\Weyl H_2)^\mc$, and $(O_\Weyl H_3)^\mc$ by Monte Carlo sampling of the classical shell on a grid of energies around $\bar E$, obtain $\ln\V(E)$ on the same grid from the relation $\partial_E\ln\V = \langle (N-3)/2K\rangle$ with $K=E-V(\x)$ the kinetic energy, and take the derivatives $D^n/DE^n$ from smooth fits. The only approximations are the truncation of the expansion at order $\hbar^2$, the sampling noise, and the fit error. App.~\ref{appendix:FPUT_numerics} describes the procedure, its validation against the exactly solvable harmonic chain, and the energy sum rule that the corrections satisfy identically.

Since $\hbar$ enters Eq.~\eqref{eq:fput_delta} only through the prefactor, the size of the corrections is controlled by the dimensionless ratio
\begin{equation}\label{eq:fput_zeta}
 \zeta_k=\frac{\hbar\omega_k}{\Tmc(\bar E)},\qquad \Tmc(\bar E)=\Bigg(\frac{\d\ln\V}{\d E}\Bigg)^{-1},
\end{equation}
where $\Tmc(\bar E)$ is the microcanonical temperature of the shell, the inverse of the $\beta^\mc_E$ of Eq.~\eqref{eq:full_derivative}. The ratio $\zeta_k$ compares the energy of a phonon with the temperature of the shell it lives in, and the classical limit is $\zeta_k\to0$.

\subsubsection{Quantum corrections tilt a flat classical spectrum}
\label{sec:fput_weak}

Classically one expects equipartition, meaning that every mode carries the same average energy. For the FPUT ring this expectation holds exactly, at every interaction strength. For any ensemble whose phase-space weight depends on $(\x,\p)$ only through $H$, the classical averages $\langle E_k\rangle$, $\langle T_k\rangle$, and $\langle U_k\rangle$ are independent of $k$, because the momentum distribution is isotropic and the bond variables enter the configurational weight symmetrically. Versions of this observation appear in Refs.~\cite{Gershgorin2007,HenrySzeredi1995,Spohn2014,Grava2020}. A self-contained proof is given in App.~\ref{appendix:FPUT_proofs}.

The quantum corrections break this classical degeneracy. We examine them starting from the harmonic limit, where the quantum side is exactly solvable, and then add the nonlinearity. At $\beta=0$ the chain is a collection of independent phonons, and the expansion gives
\begin{equation}\label{eq:Ek_cor_harmonic}
 \Delta\langle E_k\rangle = \frac{\hbar^{2}(N-2)}{12\,\bar E} \Big(\omega_k^{2}-\frac{2N}{N-1}\Big)+\O(\hbar^{4}),
\end{equation}
so that at fixed total energy the soft modes lose energy to the stiff ones. This is the microcanonical counterpart of the familiar canonical statement that a phonon of frequency $\omega_k$ at temperature $T$ carries
\begin{equation}\label{eq:fput_coth}
 E_k = \frac{\hbar\omega_k}{2}\coth\frac{\hbar\omega_k}{2T},
\end{equation}
which approaches equipartition at high temperature and the zero-point value $\hbar\omega_k/2$ at low temperature. Eq.~\eqref{eq:Ek_cor_harmonic} can be obtained by expanding Eq.~\eqref{eq:fput_coth} up to second order in $\hbar$ and taking the inverse Laplace transform. Eq.~\eqref{eq:fput_coth} also explains why large corrections can still be controlled. Expanded in $\hbar$, its right-hand side is $T[1+\zeta^2/12-\zeta^4/720+\dots]$ with $\zeta=\hbar\omega_k/T$, a series that converges for $\zeta<2\pi$ with each term suppressed by $(\zeta/2\pi)^2$ relative to the previous one.
There is thus a wide window in which the leading correction can capture quantum effects.

The two terms of Eq.~\eqref{eq:fput_delta} lead to different effects, both of which survive at strong coupling: $H_2$ moves the spectrum as a whole and $H_3$ tilts it. The reason is that $H_2$ in Eq.~\eqref{eq:fput_H2H3} is a symmetric function of the bonds, so the same exchangeability that makes the classical profile flat forces its contribution to be identical for every mode. All $k$-dependence of the corrections, in Eq.~\eqref{eq:Ek_cor_harmonic} and everywhere below, therefore comes from the $H_3$ term, which contains the forces and the relative momenta of neighboring particles. The argument uses only the symmetry of the ring, not the form of the springs, and it also establishes that at order $\hbar^2$ the corrections are exactly linear in $\omega_k^2$ at every strength (App.~\ref{appendix:FPUT_proofs}), a fact we exploit at strong coupling.

\begin{figure}
 \centering
 \includegraphics[width=0.98\columnwidth]{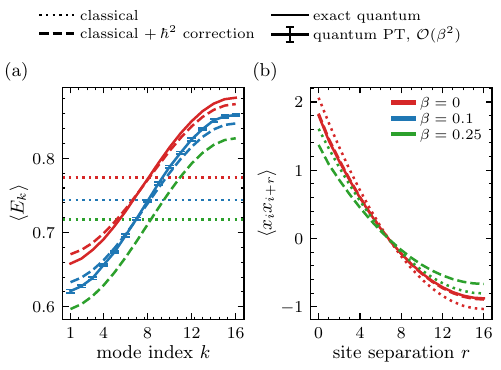}
 \caption{Mode energies (a) and equal-time correlation functions (b) of the FPUT ring at $\beta=0$ (red), $\beta=0.1$ (blue), and $\beta=0.25$ (green) in the microcanonical ensemble with $N=32$, $\bar E=24$, $\hbar=0.7$. Dotted lines show the classical results and dashed lines the corrected results, Eq.~\eqref{eq:fput_delta}. The solid line at $\beta=0$ is the exact quantum result. The solid line at $\beta=0.1$ is quantum perturbation theory to second order in $\beta$, with error bars corresponding to the estimated $\O(\beta^3)$ truncation error (App.~\ref{appendix:FPUT_numerics}).
 Panel (b) omits $\beta=0.1$ for readability. Statistical errors of the other curves are smaller than the line width.}
 \label{fig:fput_weak}
\end{figure}

Weak nonlinearity changes this picture only quantitatively. The classical mode energies remain exactly flat, and are lowered because a share of the energy now resides in $V_{\rm nl}$. FIG.~\ref{fig:fput_weak} tests both the flat classical profile and the tilt against quantum results for $N=32$ at $\bar E=24$ and $\hbar=0.7$, which places the stiffest modes at $\zeta_k\approx1.75$. Because the classical profiles are exactly flat, all $k$-dependence in the figure is a quantum effect. At $\beta=0$ the numerical evaluation of Eq.~\eqref{eq:fput_delta} tilts the flat profile, and the exact quantum result, obtained by filtering the harmonic spectrum, lies on top of the corrected curve up to the expected $\hbar^4$ difference of about one percent at the zone edge. At weak coupling ($\beta=0.1$) the corrected profile tilts the same way about a lower flat value, and quantum perturbation theory to second order in $\beta$ confirms it with the same accuracy, with deviations from the corrected curve at the band edges matching the $\O(\hbar^4)$ difference found at $\beta=0$. At $\beta=0.25$ the corrected profile tilts in the same way about a still lower flat value, but here perturbation theory in $\beta$ can no longer serve as a reference, as its second-order term is already larger than its first, i.e., the series stops converging at second order. The same data determine the equal-time correlation functions through $\langle x_ix_{i+r}\rangle=\frac1N\sum_k\cos(2\pi kr/N)\,2U_k/\omega_k^2$, shown in panel (b). Quantum corrections flatten the correlation profile relative to the classical result, reducing both the short-distance correlations and the anticorrelations across the ring.

\subsubsection{Classical bond stiffness sets the size of the corrections}
\label{sec:fput_strong}

\begin{figure}
 \centering
 \includegraphics[width=0.98\columnwidth]{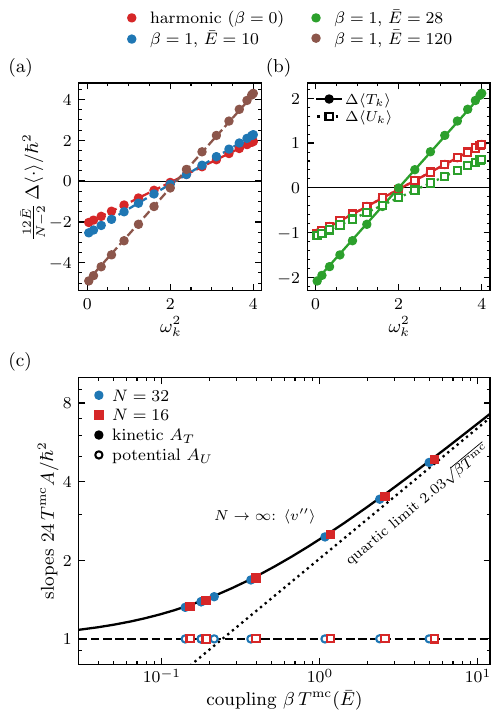}
 \caption{Quantum corrections in the FPUT ring at strong coupling. (a) Corrections to the mode energies. Dashed lines are the thermodynamic-limit prediction, with slopes $(1+\langle v''\rangle^\mc)\hbar^2/[24\Tmc]$ from Eq.~\eqref{eq:fput_ratio} and intercepts fixed by the sum rule. (b) Kinetic and potential parts of the corrections, with lines of the same slopes. (c) Kinetic (filled symbols) and potential (open symbols) slopes compared with the (exact) finite-$N$ potential law $24\Tmc A_U/\hbar^2=1$ [Eq.~\eqref{eq:fput_AU}, dashed] and the thermodynamic-limit kinetic stiffness $\langle v''\rangle$ (solid); the dotted line is the pure-quartic limit $2.03\sqrt{\beta\Tmc}$ [Eq.~\eqref{eq:fput_quartic_class}]. Microcanonical ensemble, with $N=32$, $\beta=1$ in (a,b) and $N=16,32$, $\beta=0.25,1$ in (c).}
 \label{fig:fput_strong}
\end{figure}

At stronger coupling, where direct quantum benchmarks are not available for the parameters studied here, the leading corrections remain closely related to the classical mean bond stiffness,
\begin{equation}\label{eq:fput_stiffness}
 \langle v''\rangle^\mc(\bar E)
 = 1+3\beta\langle r^2\rangle^\mc.
\end{equation}
This quantity increases as classical fluctuations sample the stiffer parts of the anharmonic potential. At order $\hbar^2$, the corrections remain linear in $\omega_k^2$ at any coupling (App.~\ref{appendix:FPUT_proofs}),
\begin{equation}\label{eq:fput_slopes}
 \Delta\langle T_k\rangle=A_T\omega_k^2+B_T,\qquad
 \Delta\langle U_k\rangle=A_U\omega_k^2+B_U.
\end{equation}

The kinetic and potential slopes respond differently to the nonlinearity. For any $N\ge4$, the potential slope retains its harmonic form exactly, while the ratio $A_T/A_U$ is fixed by a kinetic-energy-weighted average of the bond stiffness (App.~\ref{appendix:FPUT_proofs}):
\begin{equation}\label{eq:fput_ratio}
 A_U=\frac{\hbar^2}{24\,\Tmc(\bar E)},
 \qquad
 \frac{A_T}{A_U}=\frac{\langle v''/K\rangle^\mc}{\langle 1/K\rangle^\mc}
 \simeq\langle v''\rangle^\mc(\bar E),
\end{equation}
where $K=\bar E-V(\x)$ is the total kinetic energy [FIG.~\ref{fig:fput_strong}(a,b)]. Because stretched bonds increase $v''$ while reducing $K$, $v''$ and $1/K$ are positively correlated on a fixed-energy shell, which accounts for the small positive $\O(1/N)$ excess of $A_T/A_U$ over the thermodynamic-limit curve $\langle v''\rangle$ in FIG.~\ref{fig:fput_strong}(c).

Physically, stronger restoring forces stiffen the effective mode frequencies and enhance the quantum momentum fluctuations in $\Delta\langle T_k\rangle$, whereas the leading quantum correction to the mode displacements $\langle|X_k|^2\rangle$ is independent of the stiffness, leaving $\Delta\langle U_k\rangle=\tfrac12\omega_k^2\Delta\langle|X_k|^2\rangle$ at its harmonic slope. The leading quantum response therefore retains a simple connection to classical curvature even beyond the weakly nonlinear regime. In the quartic-dominated regime $\beta\Tmc\gg1$, $\langle v''\rangle\propto\sqrt{\beta\Tmc}$ (App.~\ref{appendix:FPUT_proofs}), so at fixed coupling the kinetic slope decreases as $(\Tmc)^{-1/2}$, more slowly than the $(\Tmc)^{-1}$ potential slope.

At fixed total energy, the corrections also increase the nonlinear potential energy in the regimes studied, with a compensating decrease of the total harmonic mode energy,
$\sum_{k\neq0}\Delta\langle E_k\rangle=-\Delta\langle V_{\rm nl}\rangle$.
In particular, we find $\Delta\langle r^2\rangle<0$ but
$\Delta\langle r^4\rangle>0$. The correction therefore changes the shape of the bond distribution rather than simply rescaling its width.

\subsection{Bose--Hubbard chain}\label{sec:BH}

As a second example we study the Hubbard model of spinless bosons,
\begin{align}\label{eq:H_BH}
\hat H_{\rm BH} =-J\sum_{\langle ij\rangle} (\hat a_i^\dagger \hat a_j + \hat a_j^\dagger \hat a_i) + \frac{U}{2}\sum_{i}\hat a_i^{\dagger 2}\hat a_i^2 ,
\end{align}
on a ring of $N$ sites, so that $\hat a_{N+1} \equiv \hat a_1$ and the first term above sums over nearest-neighbor bonds $\langle ij\rangle$. Since $\hat H_{\rm BH}$ commutes with the total number $\hat n=\sum_i \hat a^\dagger_i \hat a_i$, we work in the sector $\hat n = n$ with filling $\bar n = n/N$. In the following, we apply the approach of Sec.~\ref{sec:Wigner_formalism} to the Bose--Hubbard model, first in the quantum rotor limit and subsequently for the full model, which serves to highlight the role of the choice of phase-space variables.

To find the classical limit of this model we rescale the fields to unit density, $\hat a_i=\sqrt{\bar n}\,\hat\psi_i$, so that
\begin{align}\label{eq:BH_rescaled}
\frac{\hat H_{\rm BH}}{\bar n}={}&-J\sum_{\langle ij\rangle}(\hat\psi_i^\dagger\hat\psi_j+\hat\psi_j^\dagger\hat\psi_i)+\frac g2\sum_i\hat\psi_i^{\dagger2}\hat\psi_i^2\,,\nonumber\\
&[\hat\psi_i,\hat\psi_j^\dagger]=\frac{\delta_{ij}}{\bar n}\,,
\end{align}
where $g\equiv U\bar n$ is the interaction energy per particle. The inverse filling therefore plays the role of an effective Planck constant, $\hbar_{\rm eff} = 1/\bar n$. At fixed $g$ the rescaled Hamiltonian does not contain $\bar n$, and the filling appears only in the commutator of the fields.

The observable we follow is the one-body coherence between sites a distance $r$ apart,
\begin{equation}\label{eq:BH_C}
    C(r) = \frac{1}{2}\left\langle \hat \psi_i^\dagger\hat \psi_{i+r}+\hat \psi_{i+r}^\dagger\hat \psi_i\right\rangle\,,
\end{equation}
normalized so that $C(0)=1$. It measures how far phase coherence extends along the chain and is the lattice analog of the equal-time correlation functions of the FPUT chain [FIG.~\ref{fig:fput_weak}(b)]. As with FPUT, we work in the microcanonical ensemble at fixed total energy $E$ and energy per site $e\equiv E/N$, i.e., the Gaussian filter ensemble extrapolated to $\sigma\to 0$.

\subsubsection{The quantum rotor limit of $g\gg J$}\label{sec:BH_rotor}

At large filling the bosons are described by their density and phase, $\hat\psi_i\simeq e^{i\hat\varphi_i}\sqrt{1+\hat p_i}$, where $\hat p_i=\delta\hat n_i/\bar n$ is the relative density deviation and $[\hat\varphi_i,\hat p_j]=i\delta_{ij}/\bar n$. If in addition the interaction is strong such that $g\gg J$, the density deviations are small and the hopping depends on the phases alone. The model then becomes a chain of quantum rotors, $\hat H_{\rm rot}=\frac g2\sum_i\hat p_i^2+\sum_iv(\hat\theta_i)$, with $\hat\theta_i=\hat\varphi_{i+1}-\hat\varphi_i$ the phase difference across bond $i$ and $v$ the spring potential. Its Weyl symbol is the same expression with the operators replaced by numbers,
\begin{equation}\label{eq:BH_rotor}
    H_{\rm rot}=\frac g2\sum_{i} p_i^2+\sum_{i}v( \theta_i),\qquad v( \theta)=2J_r\,(1-\cos\theta),
\end{equation}
with $J_r=J(1+1/2\bar n)$. In unscaled variables this is the Hamiltonian of a Josephson-junction chain, $\frac U2\sum_i\delta\hat n_i^2+E_J\sum_i(1-\cos\hat\theta_i)$ with Josephson energy $E_J=2J(\bar n+\tfrac12)$, a standard description of the superfluid side of the Bose--Hubbard model~\cite{Fisher1989,Fazio2001}.

Eq.~\eqref{eq:BH_rotor} describes a ring of particles coupled by nearest-neighbor springs, like the FPUT chain of Eq.~\eqref{eq:H_FPUT} but with a cosine spring. The phases $\varphi_i$ play the role of the displacements and the density deviations $p_i$ that of the momenta, and the mass is $1/g$. The coherence of Eq.~\eqref{eq:BH_C} becomes
\begin{equation}
    C(r)=\left(1+\frac{1}{2\bar n}\right)\langle\cos(\varphi_{i+r}-\varphi_i)\rangle\,,
\end{equation}
a function of the displacements only, like the correlations of FIG.~\ref{fig:fput_weak}(b). The corrections to microcanonical averages are then given by Eq.~\eqref{eq:fput_delta} with $\hbar\to 1/\bar n$ and the rotor correction functions of Eq.~\eqref{eq:BH_rotor_H2H3} in App.~\ref{appendix:BH_rotor}. Fixing the total particle number fixes the total momentum, $\sum_ip_i=0$. This is the analog of the center-of-mass constraint of Eq.~\eqref{eq:MC_FPUT}, with the global phase as the free conjugate coordinate. The phase space of the sector is that of $N-1$ relative phases and their momenta.

At fixed $e/J_r$, the leading $\hbar_{\rm eff}^2$ correction to the phase correlations scales as $g/(J_r\bar n^2)$. In the regime studied below, this correction enhances the coherence, with a larger relative effect at longer distances. This trend is consistent with the harmonic picture: at fixed total energy, quantum corrections redistribute energy from low- to high-frequency modes, reducing the long-wavelength phase fluctuations that suppress coherence over large separations.

\begin{figure}
    \centering
    \includegraphics[width=0.98\columnwidth]{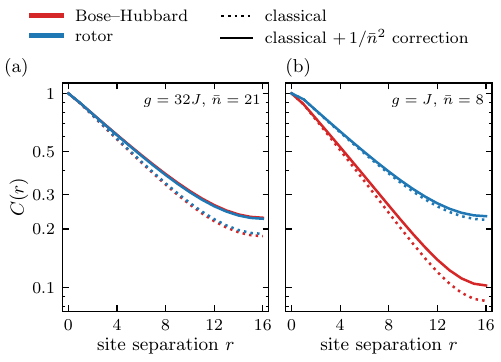}
    \caption{Coherence $C(r)$ of the Bose--Hubbard ring (red) and of the rotor chain (blue), (a) at $g=32J$, $\bar n=21$ and (b) at $g=J$, $\bar n=8$. Dotted lines are classical results and solid lines include the correction of order $1/\bar n^2$. Microcanonical ensemble, $N=32$, excitation energy $0.5J$ per site.}
    \label{fig:BH_rotor}
\end{figure}

FIG.~\ref{fig:BH_rotor}(a) shows the classical and corrected coherence of the rotor chain at $g = 32 J$. The corrected curve lies above the classical one by an amount that grows with distance. The red curve shows the full Bose--Hubbard model at the same parameters, computed with the method described in the next section. It differs from the rotor chain by a few percent at the largest distance, much less than the quantum correction itself. We note that at these parameters the cosine spring is strongly anharmonic and phase slips across the ring are frequent, so the perturbative reference used for the FPUT chain fails here. In its place, path-integral Monte Carlo of the rotor chain in the Gibbs ensemble confirms the $\hbar$-expansion in that ensemble up to the expected $\O(\bar n^{-4})$ difference, a few percent at $r=N/2$ (App.~\ref{appendix:BH_rotor}).

The rotor approximation requires small relative density fluctuations, while the semiclassical expansion requires the phase-mode quantum energy scale $\sqrt{gJ_r}/\bar n$ to remain small compared with the excitation energy per site. These conditions are distinct; the comparison with the full model tests the accuracy of the rotor approximation at the parameters used here.

\subsubsection{Full Bose--Hubbard model away from the rotor limit}
For general $g/J$ the bosons map onto canonical pairs,
\begin{equation}
    \hat x_i=\frac{\hat\psi_i+\hat\psi_i^\dagger}{\sqrt2},\quad \hat p_i = \frac{\hat\psi_i-\hat\psi_i^\dagger}{\sqrt2i},\quad [\hat x_i,\hat p_j]=\frac{i\delta_{ij}}{\bar n}\,,
\end{equation}
so the inverse filling enters the same way as $\hbar$ does in Sec.~\ref{sec:formalism}, and the expansion applies unchanged. While such a mapping is useful, in what follows we will use the complex amplitudes $\psi_i=(x_i+ip_i)/\sqrt2$ and $\psi_i^*$ as phase-space coordinates. This allows us to write the Hamiltonian in a short polynomial form, in which the particle number is the squared length $\sum_i |\psi_i|^2$ and generates the global phase rotation $\psi_i\to e^{i\alpha}\psi_i$.

Writing $\rho_i=|\psi_i|^2$, the Weyl symbol of Eq.~\eqref{eq:BH_rescaled} is
\begin{align}\label{eq:BH_HW}
H_{\rm BH}={}&-J\sum_{\langle ij\rangle} (\psi_i^*\psi_j+\psi_j^*\psi_i) +\frac g2\sum_i\rho_i^2
-\frac g{\bar n}\rho+\frac{gN}{4\bar n^2},
\end{align}
where $\rho=\sum_i\rho_i$. On the shifted number sphere defined below, the last two terms are constant, so the Hamiltonian reduces to that of the discrete nonlinear Schr\"odinger equation
\cite{Zakharov1970,rasmussen2000}, up to an energy shift.

At fixed particle number $n=N\bar n$, the leading phase-space calculation samples the shifted sphere
$\rho=\sum_i|\psi_i|^2=\rho_n\equiv N(1+1/(2\bar n))$ with weight $w(H_{\rm BH})$. For the off-site coherence, the observable symbol is $\operatorname{Re}(\psi_i^*\psi_{i+r})$. The correction of order $1/\bar n^2$ includes both the usual Moyal terms and additional terms from the number projector. All terms are evaluated by classical Monte Carlo sampling, with the normalization expanded to the same order. The fixed-number formulas and numerical procedure are given in App.~\ref{appendix:BH}.

FIG.~\ref{fig:BH_rotor}(b) compares the full Bose--Hubbard model with the rotor chain at $g=J$. The full model has faster-decaying classical coherence and a substantially larger quantum correction, showing that density fluctuations neglected in the rotor approximation affect both results. In both models, the correction enhances coherence, with a larger relative effect at longer distances. This contrasts with the close agreement at strong interaction in FIG.~\ref{fig:BH_rotor}(a). The larger filling used in panel (a) keeps the stronger-interaction calculation in the semiclassical regime.

\subsubsection{Benchmark against exact methods}
\label{sec:BH_benchmark}

Because each fixed-number sector is finite dimensional, the construction can be checked against exact results at many-body sizes. We compare it on the on-site fluctuation $\langle\hat n_i^2\rangle$ or, in the rotor language, the kinetic energy $\frac{g}{2}\sum_i \langle \hat p_i^2\rangle$ up to a constant factor. The ensemble is the Gaussian filter ensemble at fixed $(\bar E,n)$, centered on the peak of the density of states. The references are full exact diagonalization (ED) and, for chains beyond its reach, Gaussian-filtered traces evaluated by the kernel polynomial method (KPM)~\cite{Weisse2006}.

\begin{figure}
    \centering
    \includegraphics[width = 0.95\linewidth]{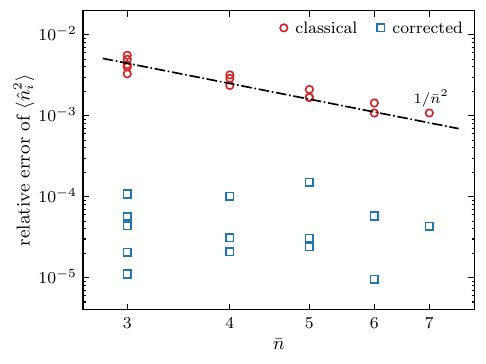}
    \caption{Relative error of the classical and corrected results for the on-site fluctuation $\langle \hat n_i^2\rangle$ in the Bose--Hubbard chain as a function of filling. The exact references are ED for sector dimensions up to $D_{N,n}\approx 10^5$ and KPM filtered traces up to $D_{N,n}\approx2\times10^8$. The dash-dotted line is a guide $\propto 1/\bar n^2$. Gaussian filter ensemble at the DOS peak, $N=5$--$10$, $\bar n = 3$--$7$, $g=1$, $\sigma = 1.5\sqrt N$.}    \label{fig:BH_benchmark}
\end{figure}

The classical result deviates at order $1/\bar n^2$, and the corrected result is indistinguishable from the references at their combined noise floor of $10^{-5}$--$10^{-4}$, set by Monte Carlo sampling and by the KPM references, as shown in FIG.~\ref{fig:BH_benchmark}. The two errors keep the same ordering at every energy window tested. Sec.~\ref{sec:BH_eth} scans this benchmark in window width, down to windows a few level spacings wide.

\section{Non-perturbative corrections}
\label{sec:nonperturbative_corrections}

The expansion of Sec.~\ref{sec:Wigner_formalism} describes the smooth part of the DOS and stationary observables, but not their spectral fluctuations. The energy window must suppress these fluctuations below the desired accuracy. We examine this requirement through periodic-orbit contributions in the two-dimensional oscillator and eigenstate fluctuations in the ergodic Bose--Hubbard chain.

\subsection{Periodic-orbit contributions}
\label{sec:periodic_orbits}

The oscillatory DOS is described semiclassically by the Gutzwiller and Berry--Tabor trace formulas~\cite{Gutzwiller1967,Berry1976,Berry1977},
\begin{equation}\label{eq:trace_formulas}
 \delta g_{\rm osc}
 =\frac{1}{\pi\hbar}\sum_\gamma\mathcal A_\gamma
 \cos\left(\frac{S_\gamma}{\hbar}+\Phi_\gamma\right),
\end{equation}
where $\gamma$ labels periodic orbits or orbit families, including repetitions, $S_\gamma$ is the action, and $\mathcal A_\gamma$ and $\Phi_\gamma$ are their amplitudes and phases. Since $\T_\gamma=\d S_\gamma/\d E$, each contribution oscillates on an energy scale $2\pi\hbar/\T_\gamma$. Analogous contributions occur in stationary observables (App.~\ref{appendix:SFF}).

The oscillation scale should be distinguished from its amplitude. For $N$ independent degrees of freedom after reduction by continuous symmetries, $\bar g\propto\hbar^{-N}$. A nondegenerate isolated orbit therefore contributes a relative amplitude of order $\hbar^{N-1}$, whereas a generic integrable torus family contributes at order $\hbar^{(N-1)/2}$~\cite{Berry1976, BerryTabor1977PRSL}, as follows from the amplitudes in Eqs.~\eqref{eq:gutzwiller} and~\eqref{eq:berry_tabor} in App.~\ref{appendix:SFF}. For $N=2$, both can exceed the smooth $\O(\hbar^2)$ correction, while individual short-orbit contributions become less important as $N$ increases.

These periodic orbit contributions are significant in few-body systems. Noting that a Gaussian energy filter suppresses such terms by $\exp[-\sigma^2\T_\gamma^2/(2\hbar^2)]$
(App.~\ref{appendix:SFF}), the damping of the shortest orbit contribution sets in at
\begin{equation}\label{eq:min_sigma}
 \sigma\gtrsim\frac{\hbar}{\T_{\min}},
 \qquad\text{or}\qquad
 \tilde\sigma\gtrsim\frac{1}{\tilde\T_{\min}}.
\end{equation}
The width needed to reach a specified accuracy also depends on the orbit amplitude. In particular, an orbit contribution already below that accuracy imposes no additional smoothing requirement.

For the two-dimensional oscillator, we extract $\T_{\min}$ from the (filtered) spectral form factor,
\begin{equation}\label{eq:SFF}
 K(\eta)=
 \frac{\left|\sum_n\tilde w(E_n)e^{-i\eta E_n}\right|^2}
 {\sum_n\tilde w(E_n)},
\end{equation}
where $\tilde w$ selects a classically narrow energy interval containing many oscillations. An orbit of period $\T_\gamma$ produces a peak near $\eta=\T_\gamma/\hbar$.

The Gaussian damping explains the residual oscillations in FIG.~\ref{fig:error_comparison_2d}. At $\hbar=2.5$, the chosen window suppresses them below the classical error but not below the smaller error of the corrected result. At $\hbar=1$, the stronger damping makes them no longer visible.

\subsection{Fluctuations in ergodic many-body systems}

In ergodic models satisfying ETH, diagonal matrix elements of local observables fluctuate weakly about a smooth function,
$O_{nn}=\bar O(E_n)+\delta O_n$, where $\delta O_n\sim \bar g(E)^{-1/2}$~\cite{JMDeutschPhysRevA.43.2046,SrednickiPhysRevE.50.888,DAlessio03052016,patil2026eigenstatethermalization}.
The $\hbar$-expansion approximates $\bar O$, while the contribution of the residuals to the stationary ensemble is
suppressed by the many-body density of states, $\bar g(E)^{-1/2}\propto \hbar^{N/2}$ (App.~\ref{appendix:ETH_noise}). For statistical ensembles of finite energy width the suppression is even stronger, $\bar g(E)^{-1}$, because of exponentially many contributions in the statistical average $\sum_n p_n O_{nn}$ with generally uncorrelated $\delta O_n$. In App.~\ref{appendix:ETH_noise} we show that these fluctuations additionally scale with the Thouless time and become large if the latter approaches the Heisenberg scale, i.e., when the ETH ansatz breaks down. We note that contrary to observables, in order to accurately describe the density of states in systems satisfying ETH one always has to choose energy windows containing many energy levels. This is needed to suppress random-matrix fluctuations of the level spacings.

\subsubsection{Numerical test on the Bose--Hubbard model}
\label{sec:BH_eth}

\begin{figure}[ht]
    \centering
    \includegraphics[width = 0.95\linewidth]{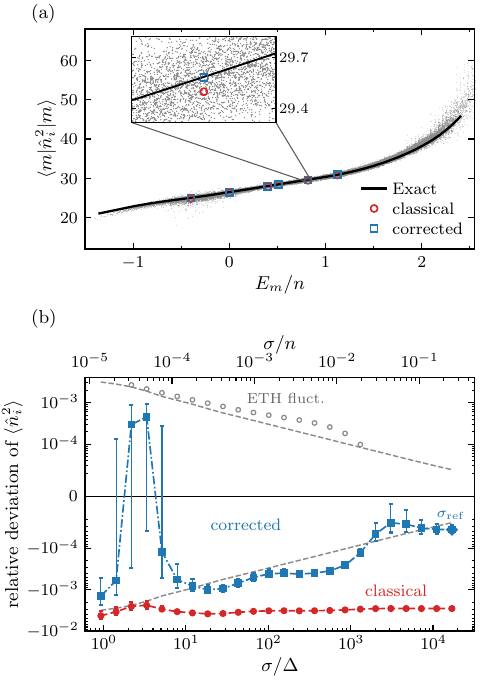}
    \caption{Dependence on the window width for the on-site fluctuation $\hat n_i^2$ in the Bose--Hubbard chain. (a) Eigenstate expectation values (gray), the exact Gaussian filter ensemble average at $\sigma = 1.5\sqrt N$ (black), and the classical (circles) and corrected (squares) results. Inset: enlarged view at the DOS peak. (b) Relative deviation of the classical and corrected results from the exact ensemble average at the DOS peak vs $\sigma$, in units of the mean level spacing $\Delta$ (bottom axis) and of the particle number (top axis). The corrected result uses the correction computed at the widest window $\sigma_{\rm ref}$ (diamond), as described in App.~\ref{appendix:BH_benchmarks}. Dashed lines show $\pm\delta O_{\rm eev}/\sqrt{N_{\rm eff}}$ with $N_{\rm eff} = 2\sqrt{\pi}\,\sigma\bar g$, Eq.~\eqref{eq:Var_eps_diag_appendix}, and gray circles the measured rms fluctuation of the exact ensemble average. $N=6$, $n=24$, $g=1$ ($D_{N,n}\approx1.2\times10^5$).}
    \label{fig:BH_eth}
\end{figure}

We test these estimates for $\hat O=\hat n_i^2$ using exact diagonalization of the six-site Bose--Hubbard chain at fixed particle number. FIG.~\ref{fig:BH_eth}(a) compares individual eigenstate expectation values and the exact Gaussian ensemble average with the classical and corrected results. The inset resolves the smooth offset removed by the quantum correction.

FIG.~\ref{fig:BH_eth}(b) shows the dependence on window width at the DOS peak. The classical deviation is nearly independent of $\sigma$ over four decades, whereas the much smaller corrected deviation becomes dominated by eigenstate fluctuations as the window narrows, in agreement with the ETH predictions.

For this scan, the corrected estimate at each width is the classical result plus the correction evaluated at the widest window $\sigma_{\rm ref}$. The estimated error from neglecting the width dependence of this correction is smaller than the resolved deviations (App.~\ref{appendix:BH_benchmarks}). The comparison shows that the correction remains useful down to windows containing only a few levels, with no additional short-orbit limitation resolved for this observable at the parameters and accuracy studied.

\section{Summary and outlook}\label{sec:discussion}

In this work we developed a semiclassical framework that allows us to systematically obtain corrections in orders of $\hbar$ to the density of states and observable expectations of general stationary ensembles. We examined the validity of this formalism for systems with one to many degrees of freedom. For single-particle systems in one dimension and for many-particle systems satisfying ETH the expansion allows one to obtain leading quantum corrections to the density of states and single-state expectation values of observables. In a two-dimensional single-particle chaotic model one needs to analyze broadened ensembles including many eigenstates to suppress contributions non-analytic in $\hbar$ due to periodic orbits. In higher-dimensions or in many-particle systems these non-analytic fluctuations are generally suppressed and one can again analyze narrow ensembles. In all the cases, we were able to reduce the errors between quantum and classical microcanonical results by several orders of magnitude. The proposed method allows one to develop a systematic $\hbar$ expansion for expectation of observables in systems with many degrees of freedom, where other numerical methods like quantum Monte Carlo or tensor networks cannot address individual highly entangled eigenstates.

\begin{acknowledgments}
This work was supported by NSF grant no. DMR-2412542 and AFOSR grant no. FA9550-21-1-0342. We thank Bernardo Barrera for helpful discussions. Large language models (OpenAI ChatGPT and Google Gemini) were used to assist with code development, technical discussions, and manuscript editing. The authors take full responsibility for the content of this paper.
\end{acknowledgments}

\appendix
\section{The \texorpdfstring{$\O(\hbar^2)$}{second-order} correction to the \texorpdfstring{$\star$}{star}-exponential}\label{appendix:A}

We derive Eq.~\eqref{eq:Weyl_expansion_of_eH} for an $\hbar$-independent classical Hamiltonian $H$. The Moyal product is $f\star g=f\exp[(i\hbar/2)\Lambda]g$, where $\Lambda=\sum_i(\lvec{\partial}_{x_i}\partial_{p_i}-\lvec{\partial}_{p_i}\partial_{x_i})$. Since $f\star_\hbar g=g\star_{-\hbar}f$, the product of any number of identical factors $H$ is even in $\hbar$. Thus $F_\Weyl=(e^{-i\eta\H})_\Weyl$ has an even expansion in $\hbar$ and obeys
\begin{equation}\label{eq:dFdeta_expansion}
 \partial_\eta F_\Weyl=-iF_\Weyl\star H,
 \qquad F_\Weyl(0)=1.
\end{equation}
Writing $F_\Weyl=e^{-i\eta H}[1+\hbar^2f_\Weyl^{(2)}+\O(\hbar^4)]$ and collecting the terms of order $\hbar^2$ gives
\begin{equation}\label{eq:hbar2proof}
 \partial_\eta f_\Weyl^{(2)}
 =i\big[(-i\eta)H_2+(-i\eta)^2H_3\big],
\end{equation}
where, for a general Hamiltonian~\cite{voros1979semi},
\begin{align}
\label{eq:H2_H3_general}
 H_2&=\frac14\sum_{ij}
 \big(H_{x_ix_j}H_{p_ip_j}-H_{x_ip_j}H_{x_jp_i}\big),\\
\begin{split}\label{eq:H3_general}
 H_3&=\frac18\sum_{ij}\big(H_{x_i}H_{x_j}H_{p_ip_j}
 +H_{p_i}H_{p_j}H_{x_ix_j}\\
 &\qquad\qquad\qquad\qquad\qquad -2H_{x_i}H_{p_j}H_{x_jp_i}\big),
\end{split}
\end{align}
and subscripts denote partial derivatives. Integrating Eq.~\eqref{eq:hbar2proof} from $\eta=0$ gives Eq.~\eqref{eq:Weyl_expansion_of_eH}. For $H=\p^2/(2m)+V(\x)$, the functions above reduce to Eq.~\eqref{eq:H2_H3}.

A useful identity relating $H_2$ and $H_3$ can be obtained by considering the phase-space vector field
\begin{equation}
    \mathbf{F}=J(\nabla^2H)J^{\mathsf T}\nabla H,\qquad J =\begin{pmatrix}
0 & \mathbf{1}_N \\
-\mathbf{1}_N & 0
\end{pmatrix},
\end{equation}
which satisfies $\nabla\cdot\mathbf{F}=8H_2$ and $\mathbf{F}\cdot\nabla H=8H_3$ by Eqs.~\eqref{eq:H2_H3_general} and~\eqref{eq:H3_general}. Using $\nabla\delta(E-H)=-\nabla H\,\partial_E\delta(E-H)$, the divergence theorem applied to $\delta(E-H)\,\mathbf{F}$ yields
\begin{equation}
\begin{aligned}
0&=\int_{\partial\mathcal{P}} d\Sigma\, \mathbf{n}\cdot\mathbf{F}\,\delta(E-H)\\
&=8\left[\V(E)H_2^\mc(E)-\frac{d}{dE}\big(\V(E)H_3^\mc(E)\big)\right],
\end{aligned}
\end{equation}
where $\mathbf{n}$ is the outward unit normal to the phase space boundary $\partial \mathcal{P}$, and we assumed that the boundary term vanishes (e.g., in cases of a confining Hamiltonian or a periodic phase space). Using the full energy derivative in Eq.~\eqref{eq:full_derivative} gives $H_2^\mc(E)=DH_3^\mc(E)/DE$. If the boundary term is nonzero but independent of the microcanonical energy $E$, it is still held that
\begin{equation}\label{eq:H2H3_identity}
\frac{D H_2^\mc(E)}{DE} = \frac{D^2 H_3^\mc(E)}{DE^2}.
\end{equation}

\section{Conserved quantities and sector projection}\label{appendix:conservation_laws}

Let $\hat Q_1,\ldots,\hat Q_S$ be the independent symmetry operators corresponding to $S$ conservation laws, i.e., they commute with one another and with the Hamiltonian $\H$. Their projectors define a joint sector, $\hat P_{\mathbf Q}=\prod_{a=1}^S\hat P_{Q_a}$, in which the stationary expectation is
\begin{equation} \label{eq:general_conservations}
 \langle\hat O\rangle_{\mathbf Q}
 =\frac{\Tr[\hat P_{\mathbf Q}w(\H)\hat O]}{\Z_{\mathbf Q}},
 \qquad \Z_{\mathbf Q}=\Tr[\hat P_{\mathbf Q}w(\H)].
\end{equation}
Cyclicity of the trace places the projector outside the remaining Moyal product
\begin{equation}\label{eq:projected_expectation}
 \langle\hat O\rangle_{\mathbf Q}={}\frac{1}{\Z_{\mathbf Q}}\int\frac{\d^N\x\,\d^N\p}{(2\pi\hbar)^N}
 (\hat P_{\mathbf Q})_\Weyl\times\big([w(\H)]_\Weyl\star O_\Weyl\big).
\end{equation}
When the projector symbol is known, the projection can be kept exact while the remaining product is expanded in $\hbar$. The normalization is expanded to the same order.

For the integer particle number of the Bose--Hubbard model,
\begin{equation}
 \hat P_n=\int_0^{2\pi}\frac{\d\xi}{2\pi}
 e^{i\xi(n-\hat n)}.
\end{equation}
The number operator generates a global phase rotation, so the Weyl symbol of this projector is known explicitly. App.~\ref{appendix:BH_kernel} uses this fact to obtain the additional corrections associated with fixed particle number.

One can also view Eq.~\eqref{eq:general_conservations} as a generalization of our formalism in Sec.~\ref{sec:Wigner_formalism}. The above example of the additional particle number conservation entails modifications to Eqs.~\eqref{eq:Wigner1} and~\eqref{eq:FFourier}
\begin{align}
\Big[\hat{P}_n \DM (\H)\Big]_\Weyl^{}
&= \frac{1}{\mathcal{Z}_\mathbf{Q}}\int dE \, w(E) \,\mathcal{F}\left[e^{-i\eta\H-i\xi\hat n} \right]_\Weyl^{},
\end{align}
with the extended Weyl symbol of the Fourier transform
$$\mathcal{F}\left[e^{-i\eta\H-i\xi\hat n}\right]_\Weyl^{} = \iint \frac{\d\xi}{2\pi} \frac{\d\eta}{2\pi} \, e^{i \eta E + i \xi n} F_\Weyl^{} \star \Big(e^{-i\xi\hat n}\Big)_\Weyl^{}.$$

\section{\texorpdfstring{$\O(\hbar^2)$}{Second order in hbar} correction to the Bohr--Sommerfeld rule}\label{appendix:BS_corrections}

Consider a smooth one-dimensional well with two turning points. Taking $w(E')=\Theta(E-E')$ in Eq.~\eqref{eq:Z_order_2} and integrating by parts using Eq.~\eqref{eq:full_derivative} gives the smooth number of levels below $E$:
\begin{align}
\label{eq:N_smooth}
 \bar{\mathcal N}(E)&={}\frac{1}{2\pi\hbar}\bigg[\mathcal S(E)\\
 &-\hbar^2\V(E)\left(\frac12\frac{D H_2^\mc}{DE}
 -\frac13\frac{D^2 H_3^\mc}{DE^2}\right)\bigg]+\O(\hbar^3),\nonumber
\end{align}
where $\mathcal S(E)=\int^E\V(E')\,\d E'$. Using Eq.~\eqref{eq:H2H3_identity} and $H_2=V''/(4m)$ from Eq.~\eqref{eq:H2_H3} simplifies this to
\begin{equation}
 2\pi\hbar\bar{\mathcal N}(E)=\mathcal S(E)
 -\frac{\hbar^2\V(E)}{24m}\frac{D(V'')^\mc}{DE}+\O(\hbar^4).
\end{equation}
For the harmonic oscillator, $\V$ and $V''$ are constant, so the correction vanishes and $\bar{\mathcal N}(E_n)=n-\tfrac12$.

This relation is preserved order by order under smooth deformations $V(x;\lambda)$. Since $\partial_\lambda\bar{\mathcal N}(E;\lambda)$ is the smooth part of $\partial_\lambda\Tr[\Theta(E-\hat H)]=-\Tr[\delta(E-\hat H)\,\partial_\lambda\hat V]$, differentiating $\bar{\mathcal N}(E_n(\lambda);\lambda)$ gives $\bar g(E_n)[\partial_\lambda E_n-\langle\partial_\lambda\hat V\rangle_n]$, which vanishes by the Hellmann--Feynman theorem (with the expectation evaluated via Eq.~\eqref{eq:A_expectation_2}). Substituting $\bar{\mathcal N}(E_n)=n-\tfrac12$ gives Eq.~\eqref{eq:Sn_soft_2}.

\section{Semiclassical corrections in the P\"oschl--Teller potential}\label{appendix:poschl_teller}

The P\"oschl--Teller potential,
\begin{equation}
 V(x)=-\frac{\hbar^2}{2m}\lambda(\lambda+1)\operatorname{sech}^2x,
\end{equation}
has bound-state energies $E_n=-\hbar^2(\lambda-n)^2/(2m)$ for integers $0\le n<\lambda$. The corresponding eigenstates are~\cite{flugge1999}
\begin{equation}
 \psi_n(x)=\mathcal N_n\operatorname{sech}^{\lambda-n}x\,
 C_n^{(\lambda-n+\frac12)}(\tanh x),
\end{equation}
where $C_n^{(\alpha)}$ is a Gegenbauer polynomial and $\mathcal N_n$ normalizes the state. These expressions provide the quantum references for both $E_n$ and $\langle x^2\rangle$. The classical limit at fixed well depth is $\lambda\to\infty$ with $\hbar^2\lambda(\lambda+1)$ fixed, and the exact energies admit a convergent power series in $\hbar$, without non-perturbative corrections.

\begin{figure}[b!]
 \centering
 \includegraphics[width=0.89\linewidth]{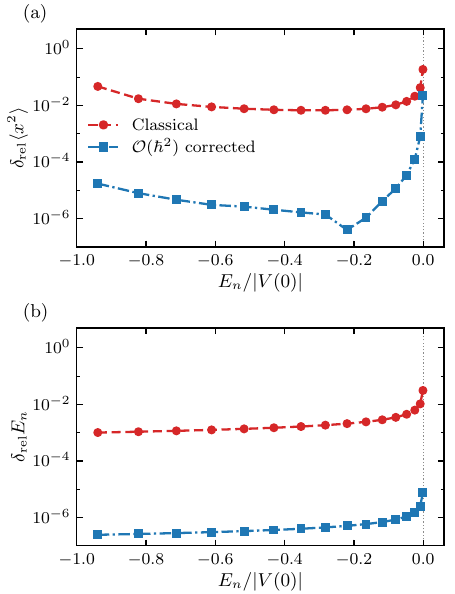}
 \caption{Relative errors of (a) $\langle x^2\rangle$ from the Wigner--Weyl expansion and (b) the energy levels $E_n$ from the Bohr--Sommerfeld rule for the P\"oschl--Teller potential, without (classical) and with $\O(\hbar^2)$ corrections. Energies are in units of the well depth $|V(0)|=\hbar^2\lambda(\lambda+1)/2m$, and the dotted line marks the escape threshold $E=0$. We use $\lambda=15.5$ and $m=\hbar=1$.}
 \label{fig:error_pt}
\end{figure}

FIG.~\ref{fig:error_pt} compares the classical and corrected results as in FIG.~\ref{fig:1d_error}. Unlike the cosine potential, this single well has no tunneling, but like the cosine potential its classical period diverges at the escape threshold $E=0$. The $\O(\hbar^2)$ correction reduces the errors in both observables throughout the range shown, although the errors grow as the threshold is approached.

\section{Trace formulas and Gaussian smoothing}\label{appendix:SFF}

For an isolated unstable periodic orbit, the amplitude in Eq.~\eqref{eq:trace_formulas} is~\cite{Gutzwiller1967,Gutzwiller1969}
\begin{equation}\label{eq:gutzwiller}
 \mathcal A_\gamma(E)=
 \frac{\T_{p,\gamma}(E)}{\sqrt{|\det(M_\gamma(E)-\mathbf 1)|}},
\end{equation}
where $\T_{p,\gamma}$ is the primitive period and $M_\gamma$ is the stability matrix transverse to the orbit. For a nondegenerate family of periodic orbits in an integrable system, the Berry--Tabor formula instead gives~\cite{Berry1976}
\begin{equation}\label{eq:berry_tabor}
 \mathcal A_\gamma(E)\propto\hbar^{-(N-1)/2}.
\end{equation}
Together with the factor $1/\hbar$ in Eq.~\eqref{eq:trace_formulas} and $\bar g\propto\hbar^{-N}$, these amplitudes give the relative powers of $\hbar$ quoted in the main text for an individual orbit or family at fixed classical parameters.

To obtain the oscillatory contribution to the Gaussian-smoothed DOS $\Z_{\sigma,\bar E}$, we integrate Eq.~\eqref{eq:trace_formulas} over the energy window. Assuming the amplitude $\mathcal A_\gamma(E)$ varies slowly across the window and expanding the action as $S_\gamma(E)\simeq S_\gamma(\bar E)+\T_\gamma(\bar E)(E-\bar E)$, the Gaussian integral yields
\begin{align}
  &\int\d E\,w^G_{\sigma,\bar E}(E)\cos\!\left(\frac{S_\gamma(E)}{\hbar}+\Phi_\gamma\right)\nonumber\\
 &\simeq  e^{-\sigma^2\T_\gamma^2/(2\hbar^2)}\cos\!\left(\frac{S_\gamma(\bar E)}{\hbar}+\Phi_\gamma\right),
\end{align}
where $\T_\gamma=\T_\gamma(\bar E)$. This is the damping factor used in Eq.~\eqref{eq:min_sigma}.

The same suppression appears in the time domain. Replacing each level in Eq.~\eqref{eq:SFF} by a Gaussian of width $\sigma$ multiplies $e^{-i\eta E_n}$ by $e^{-\sigma^2\eta^2/2}$. If the filter $\tilde w$ in Eq.~\eqref{eq:SFF} varies little over $\sigma$, the spectral form factor of the Gaussian-smoothed DOS obeys
\begin{equation}\label{eq:Gaussian_SFF}
 K_\sigma(\eta)\simeq e^{-\sigma^2\eta^2}K(\eta),
\end{equation}
which at the orbit peak $\eta=\T_\gamma/\hbar$ gives the squared amplitude damping $e^{-\sigma^2\T_\gamma^2/\hbar^2}$.

An analogous trace formula holds for the observable-weighted density $\sum_n O_{nn}\delta(E-E_n)=\Tr[\delta(E-\hat H)\hat O]$~\cite{wilkinson1987,Eckhardt1992,eckhardt1995,mehlig2001}. Its smooth part is $\bar g(E)\bar O(E)$, and its oscillatory part has the same form as Eq.~\eqref{eq:trace_formulas} with $\mathcal A_\gamma$ replaced by $\mathcal A_\gamma O_\gamma$, where $O_\gamma=\T_\gamma^{-1}\int_0^{\T_\gamma}\d t\,O[\x(t),\p(t)]$ is the time average of $O$ along the orbit. Integrating against $w^G_{\sigma,\bar E}$, dividing by $\Z_{\sigma,\bar E}$, and expanding to first order in the oscillatory terms gives
\begin{align}\label{eq:trace_formulas_obs}
 \langle\hat O\rangle_{\sigma,\bar E}&\simeq\bar O(\bar E)
 +\frac{1}{\pi\hbar\bar g(\bar E)}\sum_\gamma
 \mathcal A_\gamma[O_\gamma-\bar O(\bar E)]\\
 &\times
 e^{-\sigma^2\T_\gamma^2/(2\hbar^2)}
 \cos\!\left(\frac{S_\gamma}{\hbar}+\Phi_\gamma\right),\nonumber
\end{align}
with all orbit quantities evaluated at $\bar E$. Thus the same Gaussian window suppresses the oscillations of both the DOS and the observable, while an orbit whose average $O_\gamma$ equals $\bar O(\bar E)$ does not contribute to the latter.

\section{Numerical evaluation of the \texorpdfstring{$\hbar^2$}{hbar squared} corrections for the FPUT chain}
\label{appendix:FPUT_numerics}

\paragraph{Monte Carlo sampling.}
We evaluate Eq.~\eqref{eq:fput_delta} by classical Monte Carlo on the constrained shell of Eq.~\eqref{eq:MC_FPUT}. For momentum-independent observables, integrating out the $N-1$ independent momenta in the center-of-mass frame leaves the configurational weight $(E-V(\x))_+^{(N-3)/2}$, which we sample with single-site Metropolis moves in $8192$ independent replicas. The center-of-mass coordinate is eliminated by subtracting the mean displacement after each move, which leaves all bond extensions unchanged. For momentum-dependent observables, momenta are drawn uniformly on the sphere $\sum_i p_i^2=2[E-V(\x)]$ with $\sum_i p_i=0$, by projecting a Gaussian vector onto the zero-total-momentum subspace and normalizing its length. All required averages are measured on the same configurations at $13$ energies spanning $\pm28\%$ around $\bar E$. Low-order polynomial fits in $\ln E$, together with $\partial_E\ln\V=\langle(N-3)/(2K)\rangle$, give the full energy derivatives of Eq.~\eqref{eq:full_derivative}. Statistical errors are obtained by bootstrap over replicas.

As a consistency check, note that setting $O_\Weyl=H$ in Eq.~\eqref{eq:fput_delta} and using Eq.~\eqref{eq:H2H3_identity} gives $\Delta\langle\H\rangle=0$. Together with the energy decomposition Eq.~\eqref{eq:fput_sumrule}, this enforces
\begin{equation}\label{eq:fput_transfer_sumrule}
 \sum_{k\neq0}\Delta\langle E_k\rangle=-\Delta\langle V_{\rm nl}\rangle.
\end{equation}
This sum rule holds within statistical errors in all runs. At $\beta=0$, the numerical procedure reproduces the exact harmonic result Eq.~\eqref{eq:Ek_cor_harmonic} to about $10^{-3}$ of the band-edge correction.

\paragraph{Quantum reference at $\beta=0$.}
For the harmonic quantum reference in FIG.~\ref{fig:fput_weak}, we sample occupation states $\mathbf n=\{n_k\}$ with energies $\sum_{k\neq0}\hbar\omega_k(n_k+\tfrac12)$ using Metropolis moves and the Gaussian weight $w(E)$. Because a narrow Gaussian window biases microcanonical averages at $\O(\sigma^2)$, results at $\sigma=0.2$ and $0.35$ are extrapolated linearly in $\sigma^2$ to $\sigma\to0$.

\paragraph{Perturbation theory in $\beta$.}
For the $\beta=0.1$ quantum reference in FIG.~\ref{fig:fput_weak}(a), we evaluate the Gaussian filter ensemble perturbatively in $\beta$. We split $\hat H=\hat H_0'+\beta\hat V_{\rm off}$, absorbing the occupation-diagonal part of $\frac{\beta}{4}\sum_i\hat r_i^4$ into $\hat H_0'$ (with eigenvalues $E'_{\mathbf n}$) and treating the off-diagonal remainder $\beta\hat V_{\rm off}$ (with matrix elements $V_{\mathbf m\mathbf n}$) to second order:
\begin{align}\label{eq:fput_pt2}
 \Tr[w(\hat H)\hat E_k]&={}\sum_{\mathbf n}E_k(\mathbf n)\Big[w(E'_{\mathbf n})\\
 &+\beta^2\sum_{\mathbf m}|V_{\mathbf m\mathbf n}|^2
 w[E'_{\mathbf n},E'_{\mathbf n},E'_{\mathbf m}]\Big]+\O(\beta^3),\nonumber
\end{align}
where $w[a,a,b]=[w(b)-w(a)-w'(a)(b-a)]/(b-a)^2$, and $\Tr\,w(\hat H)$ is obtained by replacing $E_k(\mathbf n)$ with $1$. The sums are evaluated by Metropolis sampling in $\mathbf n$.

To estimate the $\O(\beta^3)$ truncation error for the error bars in FIG.~\ref{fig:fput_weak}(a), we compare Eq.~\eqref{eq:fput_pt2} with Gibbs-ensemble path-integral Monte Carlo at the same mean energy $\bar E$, finding an approximately $k$-independent offset of $0.0017(2)$, which is combined in quadrature with the sampling error.

\section{Analytic results for the FPUT chain}
\label{appendix:FPUT_proofs}

This appendix derives the analytic results for the FPUT ring quoted in Sec.~\ref{sec:fput}. The results follow most directly in real space, where permutation symmetry of the momenta and the bonds acts straightforwardly on two-point correlations.

By translation invariance on the ring, both the kinetic and harmonic potential mode energies [Eq.~\eqref{eq:fput_Ek}] are Fourier transforms of real-space correlations at separation $d$:
\begin{align}
 \langle T_k\rangle&=\frac12\sum_{d=0}^{N-1}\langle p_1p_{1+d}\rangle\,\e^{2\pi ikd/N}\,,\nonumber\\
 \langle U_k\rangle&=\frac12\sum_{d=0}^{N-1}\langle r_1r_{1+d}\rangle\,\e^{2\pi ikd/N}\,,
\end{align}
where $r_j=x_{j+1}-x_j$ are the bond extensions. Let $C_d$ denote either correlation, i.e., $\langle p_1p_{1+d}\rangle$ for $T_k$ or $\langle r_1r_{1+d}\rangle$ for $U_k$, with their $\O(\hbar^2)$ correction $\Delta C_d$. For $k\neq0$, $\sum_{d=0}^{N-1}\e^{2\pi ikd/N}=0$, so subtracting any $d$-independent constant from $C_d$ leaves the sum unchanged. In particular, if $C_d$ takes a common value $C_1$ for all $d\neq0$, only $d=0$ survives and the sum equals $\tfrac12(C_0-C_1)$, independent of $k$. More generally, for $N\ge4$, whenever $C_d$ takes a common value $C_2$ for all nonadjacent separations $2\le d\le N-2$, subtracting $C_2$ leaves only $d=0$ and $d=\pm1$. Using $C_{N-1}=C_1$ and $\cos(2\pi k/N)=1-\tfrac12\omega_k^2$ then gives
\begin{equation}\label{eq:fput_corr_lin}
 \frac12\sum_{d=0}^{N-1}C_d\,\e^{2\pi ikd/N}
 =\mathrm{const}-\frac12(C_1-C_2)\,\omega_k^2,
\end{equation}
which reduces to the flat case when $C_1=C_2$.

\subsection{Flatness of the classical mode spectrum}
We show that the classical averages $\langle T_k\rangle$ and $\langle U_k\rangle$ (and hence $\langle E_k\rangle$) are independent of $k\neq0$, as claimed in Sec.~\ref{sec:fput_weak}. In the constrained phase-space measure $\delta(X_0)\delta(P_0)\,w(H)$ [cf.\ Eq.~\eqref{eq:MC_FPUT}], the momenta $p_1,\ldots,p_N$ enter symmetrically at fixed $\x$, so permutation symmetry makes $\langle p_1p_{1+d}\rangle$ independent of $d\neq0$. Likewise, integrating out the momenta leaves a configurational weight symmetric in the bond extensions $r_1,\ldots,r_N$, subject to $\sum_{i=1}^N r_i=0$ (with a constant Jacobian from relative displacements to constrained bonds), so bond-permutation symmetry makes $\langle r_1r_{1+d}\rangle$ independent of $d\neq0$. By the flat case of the Fourier relation above, both $\langle T_k\rangle$ and $\langle U_k\rangle$ are independent of $k\neq0$. Note that this applies to any potential $v(r)$.

\subsection{Linearity of the $\O(\hbar^2)$ corrections in $\omega_k^2$}

We show that the $\O(\hbar^2)$ corrections $\Delta\langle T_k\rangle$ and $\Delta\langle U_k\rangle$ are linear in $\omega_k^2$ at any coupling [Eq.~\eqref{eq:fput_slopes}]. By Eq.~\eqref{eq:fput_corr_lin}, this is true provided that the corresponding correlation corrections $\Delta C_d$ are independent of $d$ for all nonadjacent separations $2\le d\le N-2$.

In Eq.~\eqref{eq:fput_delta} with $O_\Weyl=p_1p_{1+d}$ or $r_1r_{1+d}$, all $d$-dependence enters through $(O_\Weyl H_2)^\mc$ and $(O_\Weyl H_3)^\mc$. Because $H_2=\tfrac12\sum_{i=1}^N v''(r_i)$ [Eq.~\eqref{eq:fput_H2H3}] depends only on positions and is symmetric under bond permutations, both $(p_1p_{1+d}H_2)^\mc$ (by momentum-permutation symmetry at fixed $\x$) and $(r_1r_{1+d}H_2)^\mc$ (by bond-permutation symmetry after integrating out $\p$) are independent of $d\neq0$.

We now consider the terms $(O_\Weyl H_3)^\mc$ with
\begin{equation}\label{eq:H3_FPUT}
 H_3=\frac18\sum_{i=1}^N\big\{[v'(r_{i-1})-v'(r_i)]^2+v''(r_i)(p_{i+1}-p_i)^2\big\}\,.
\end{equation}
For $(p_1p_{1+d}H_3)^\mc$, the first term in Eq.~\eqref{eq:H3_FPUT} has no momentum dependence and thus contributes to a term independent of $d\neq 0$. Expanding $(p_{i+1}-p_i)^2=p_{i+1}^2+p_i^2-2p_ip_{i+1}$ in the second term shows that the single-site terms $v''(r_i)(p_{i+1}^2+p_i^2)$ also give a $d$-independent sum for $d\neq0$ by momentum-permutation symmetry (and translation invariance of $v''(r_i)$). Only the nearest-neighbor cross term $-\tfrac14\sum_{i=1}^N v''(r_i)p_ip_{i+1}$ distinguishes $d=\pm1$ from nonadjacent separations $2\le d\le N-2$, the latter being all equivalent under momentum permutations.

For $(r_1r_{1+d}H_3)^\mc$, averaging Eq.~\eqref{eq:H3_FPUT} over the isotropic momentum sphere at fixed $\x$ replaces $(p_{i+1}-p_i)^2$ by the $i$-independent factor $4K/(N-1)$, where $K=E-V(\x)$ is the total kinetic energy. This makes all single-bond terms in $H_3$ symmetric under bond permutations (and hence independent of $d\neq0$). Only the nearest-neighbor cross term $-\tfrac14\sum_{i=1}^N v'(r_{i-1})v'(r_i)$ distinguishes $d=\pm1$ from nonadjacent separations $2\le d\le N-2$, which are all equivalent under bond permutations.

Both $\Delta\langle p_1p_{1+d}\rangle$ and $\Delta\langle r_1r_{1+d}\rangle$ are therefore independent of $d$ for $2\le d\le N-2$. Eq.~\eqref{eq:fput_corr_lin} then yields Eq.~\eqref{eq:fput_slopes} with
\begin{equation}\label{eq:fput_linUk}
 A_{T,U}=-\frac12\big(\Delta C_1-\Delta C_2\big),
\end{equation}
where $C_d=\langle p_1p_{1+d}\rangle$ for $A_T$ and $C_d=\langle r_1r_{1+d}\rangle$ for $A_U$.

\subsection{Slopes of corrections and quartic asymptote}
We now derive Eq.~\eqref{eq:fput_ratio} for $N\ge4$, starting with $A_U$ and then $A_T$. By Eq.~\eqref{eq:fput_linUk}, $A_U=-\tfrac12\Delta\langle O_U\rangle$ with $O_U=r_1r_2-r_1r_3$. By the preceding subsection, all terms in Eq.~\eqref{eq:fput_delta} cancel between $r_1r_2$ and $r_1r_3$ except the nearest-neighbor cross term $-\tfrac14\sum_{i=1}^N v'(r_i)v'(r_{i+1})$ in Eq.~\eqref{eq:H3_FPUT}. Combining the prefactors $-\tfrac12$, $+\tfrac{\hbar^2}{3}$, and $-\tfrac14$ gives
\begin{multline}
 A_U=\frac{\hbar^2}{24\,\V(\bar E)}\times \\
 \left.\frac{\d^3}{\d E^3}
 \int\d\Gamma\,\delta(E-H)\,O_U\sum_{i=1}^N v'(r_i)v'(r_{i+1})\right|_{E=\bar E},
\end{multline}
where $\d\Gamma=\d^N\x\,\d^N\p\,\delta(X_0)\delta(P_0)$ [Eq.~\eqref{eq:MC_FPUT}]. By bond-permutation symmetry, $\int\d\Gamma\,\delta(E-H)\,r_ar_bv'(r_c)v'(r_d)$ for $a\neq b$ and $c\neq d$ depends only on how many indices $\{a,b\}$ and $\{c,d\}$ share. Denote its value $\alpha$ (both shared), $\gamma$ (one shared), or $\varepsilon$ (disjoint). Summing over the $N$ adjacent pairs $\{i,i+1\}$ gives $\alpha+2\gamma+(N-3)\varepsilon$ for $r_1r_2$ and $4\gamma+(N-4)\varepsilon$ for $r_1r_3$ (for $N\ge4$, so bonds $1$ and $3$ are nonadjacent). Their difference $\alpha-2\gamma+\varepsilon$ equals the expansion of a single four-bond integral,
\begin{align}
&\int\d\Gamma\,\delta(E-H)\,O_U\sum_{i=1}^N v'(r_i)v'(r_{i+1})=\nonumber\\
&\int\d\Gamma\,\delta(E-H)\,r_1r_2\,[v'(r_1)-v'(r_3)][v'(r_2)-v'(r_4)].
\end{align}

We evaluate this integral by integrating by parts twice in the bond variables to remove the factors $v'(r_1)-v'(r_3)$ and $v'(r_2)-v'(r_4)$. Because the bonds satisfy $\sum_{i=1}^N r_i=0$, we integrate along the tangent derivatives $\partial_{r_1}-\partial_{r_3}$ and $\partial_{r_2}-\partial_{r_4}$ (both annihilating $\sum_i r_i$). Using $\delta(E-H)[v'(r_1)-v'(r_3)]=-(\partial_{r_1}-\partial_{r_3})\Theta(E-H)$ and $\Theta(E-H)[v'(r_2)-v'(r_4)]=-(\partial_{r_2}-\partial_{r_4})(E-H)_+$, where $(E-H)_+\equiv(E-H)\Theta(E-H)$ is the positive part of $E-H$, integrating by parts twice reduces the integral to $\int\d\Gamma\,(E-H)_+$, with no boundary term because the energy shell is bounded. Since $\d^2(E-H)_+/\d E^2=\delta(E-H)$, we have $\frac{\d^3}{\d E^3}\int\d\Gamma\,(E-H)_+=\V'(E)$, yielding
\begin{equation}\label{eq:fput_AU}
 A_U=\frac{\hbar^2}{24}\frac{\V'(\bar E)}{\V(\bar E)}=\frac{\hbar^2}{24\,\Tmc(\bar E)}
\end{equation}
for every $N\ge4$.

The same procedure applies to $A_T=-\tfrac12\Delta\langle O_T\rangle$ with $O_T=p_1p_2-p_1p_3$. Only the cross term $-\tfrac14\sum_{i=1}^N v''(r_i)p_ip_{i+1}$ in Eq.~\eqref{eq:H3_FPUT} survives, reducing by momentum-permutation symmetry (and translation invariance of $v''(r_i)$) to $\int\d\Gamma\,\delta(E-H)\,v''(r_1)p_1p_2(p_1-p_3)(p_2-p_4)$. Integrating by parts twice along $\partial_{p_1}-\partial_{p_3}$ and $\partial_{p_2}-\partial_{p_4}$ (tangent to $\sum_i p_i=0$) yields $\int\d\Gamma\,(E-H)_+\,v''(r_1)$, and applying $\d^3/\d E^3$ at $E=\bar E$ gives
\begin{equation}\label{eq:fput_kinlaw}
 A_T=\left.\frac{\hbar^2}{24}\frac{D\langle v''\rangle^\mc}{DE}\right|_{E=\bar E}
 =\frac{\hbar^2}{24}\left\langle v''(r)\,\frac{N-3}{2K}\right\rangle^\mc,
\end{equation}
where the second equality follows by integrating out the $N-1$ momenta (giving the weight $(E-V)_+^{(N-3)/2}$ of App.~\ref{appendix:FPUT_numerics}) before differentiating in $E$. Combining Eqs.~\eqref{eq:fput_AU} and~\eqref{eq:fput_kinlaw} with $1/\Tmc=\langle(N-3)/(2K)\rangle^\mc$ yields Eq.~\eqref{eq:fput_ratio}. We note these results apply in general for any confining bond potential $v(r)$.

In the thermodynamic limit $N\to\infty$, $A_T/A_U\to\langle v''\rangle$ and the single-bond distribution approaches $\propto\e^{-v(r)/T}$ with $T=\Tmc(\bar E)$. For $\beta T\gg1$, the quartic weight $\propto\e^{-\beta r^4/(4T)}$ yields $\langle r^2\rangle=2[\Gamma(\tfrac34)/\Gamma(\tfrac14)]\sqrt{T/\beta}$, so Eq.~\eqref{eq:fput_stiffness} gives the dotted asymptote in FIG.~\ref{fig:fput_strong}(c),
\begin{equation}\label{eq:fput_quartic_class}
 \langle v''\rangle\to
 \frac{6\Gamma(\tfrac34)}{\Gamma(\tfrac14)}\sqrt{\beta T}
 \approx2.03\sqrt{\beta T}.
\end{equation}

\subsection{Virial constraint at fixed energy}
To see why the positive shift $\Delta\langle V_{\rm nl}\rangle>0$ at fixed total energy forces $\Delta\langle r^2\rangle<0$ and $\Delta\langle r^4\rangle>0$ in Sec.~\ref{sec:fput_strong}, we use the virial theorem $2\langle K\rangle=2\langle U\rangle+4\langle V_{\rm nl}\rangle$, which holds both classically and in quantum stationary states, with $K=\sum_{k\neq0}T_k$ and $U=\sum_{k\neq0}U_k=\tfrac12\sum_{i=1}^N r_i^2$. Eliminating $K=\bar E-U-V_{\rm nl}$ gives $2\langle U\rangle+3\langle V_{\rm nl}\rangle=\bar E$ to all orders in $\hbar$, and hence $\beta\Delta\langle r^4\rangle=-\tfrac43\Delta\langle r^2\rangle$, fixing the opposite signs of the two moments.

\section{Phase-space formalism and benchmarks for the Bose--Hubbard chain}\label{appendix:BH}

This appendix derives the phase-space formulas and details the numerical benchmarks for the Bose--Hubbard ring of Sec.~\ref{sec:BH}, first in the rotor limit and then for the full model at fixed particle number $n=N\bar n$. Throughout, we write $\hat H=\hat H_{\rm BH}/\bar n$, with Weyl symbol $H=H_{\rm BH}$ [Eq.~\eqref{eq:BH_HW}], and expand in $1/\bar n$ at fixed $g$.

\subsection{Rotor chain}\label{appendix:BH_rotor}

The fixed-number constraint $\sum_i p_i=0$ removes the momentum conjugate to the global phase. Switching to the $N-1$ relative phases $q_a=\varphi_a-\varphi_N$ and momenta $p_a$ ($a=1,\ldots,N-1$), and eliminating $p_N=-\sum_a p_a$, gives the reduced Hamiltonian
\begin{equation}
 H_{\rm rot}=\frac g2\left[\sum_a p_a^2+\left(\sum_a p_a\right)^2\right]+\sum_i v(\theta_i),
\end{equation}
where $q_N=0$, $q_{N+1}=q_1$, and $\theta_i=q_{i+1}-q_i$. The Weyl symbols of $H_{\rm rot}$ and of the coherence $C(r)$ coincide with their classical expressions. Applying Eq.~\eqref{eq:H2_H3_general} gives
\begin{align}\label{eq:BH_rotor_H2H3}
 H_2=&\frac g2\sum_i v''(\theta_i),\nonumber\\
 H_3=&\frac g8\sum_i[v'(\theta_{i-1})-v'(\theta_i)]^2\nonumber\\
 &+\frac{g^2}{8}\sum_i v''(\theta_i)(p_{i+1}-p_i)^2.
\end{align}
These functions enter Eq.~\eqref{eq:fput_delta} with $\hbar=1/\bar n$.

Because $H_{\rm rot}$, $H_2$, and $H_3$ are at most quadratic in the momenta while $C(r)$ depends only on the phases, we integrate out the momenta analytically in the Gaussian filter ensemble Eq.~\eqref{eq:A_expectation_2}, leaving a configurational weight for the $N-1$ relative phases. We sample this weight by Metropolis updates combining local phase moves with global twists $\varphi_j\to\varphi_j\pm 2\pi j/N$ to explore different winding sectors (net $2\pi$ phase windings around the ring). Extrapolating Eq.~\eqref{eq:A_expectation_2} linearly in $\sigma^2\to0$ from two narrow widths (a $1$--$2\%$ shift) yields the microcanonical curves of FIG.~\ref{fig:BH_rotor}.

At the energy of FIG.~\ref{fig:BH_rotor}(a), the $\pm1$ winding sectors carry $19\%$ of the classical weight. Perturbation theory about the zero-winding harmonic chain misses these configurations and, at second order, overestimates $C(N/2)$ by more than $40\%$. We instead benchmark the expansion against path-integral Monte Carlo in the Gibbs ensemble (extrapolated from $16$ and $32$ imaginary-time slices) at the same parameters and mean energy. At $r=N/2$, path-integral Monte Carlo gives a $21.5\%$ correction to the classical coherence, compared with $18.3\%$ from the expansion. Unlike the microcanonical data in FIG.~\ref{fig:BH_rotor}, both calculations in this benchmark use the Gibbs ensemble.

\subsection{Weyl symbols and correction functions}\label{appendix:BH_symbols}

For the full Bose--Hubbard model, we rewrite the Wigner--Weyl rules of Sec.~\ref{sec:formalism} in the complex coordinates $\psi_i=(x_i+ip_i)/\sqrt2$, where $1/\bar n$ plays the role of $\hbar$. For operators $\hat A$ and $\hat B$, the phase-space trace is
\begin{equation}\label{eq:BH_trace_pairing}
 \Tr[\hat A\hat B]=\int\prod_i\frac{\bar n\,\d^2\psi_i}{\pi}\,A_\Weyl B_\Weyl,
\end{equation}
where $\d^2\psi_i=\d\operatorname{Re}\psi_i\,\d\operatorname{Im}\psi_i$, and for two phase-space functions $A$ and $B$ the Moyal product is
\begin{equation}\label{eq:star}
 A\star B=A\exp\left[\frac{1}{2\bar n}\sum_i
 (\lvec{\partial}_{\psi_i}\partial_{\psi_i^*}-\lvec{\partial}_{\psi_i^*}\partial_{\psi_i})\right]B.
\end{equation}
Let ${:}A{:}$ denote the normal-ordered symbol of $\hat A$ (putting $\hat\psi_i^\dagger$ to the left of $\hat\psi_i$ and replacing them by $\psi_i^*,\psi_i$). Its Weyl symbol is
\begin{equation}\label{eq:N2W}
 A_\Weyl=\exp\left[-\frac{1}{2\bar n}\sum_i\partial_{\psi_i}\partial_{\psi_i^*}\right]{:}A{:}.
\end{equation}
This gives $(\hat n_i/\bar n)_\Weyl=\rho_i-1/(2\bar n)$ and the observable symbols
\begin{align}\label{eq:BH_symboltable}
 (\hat n_i^2/\bar n^2)_\Weyl&=\rho_i^2-\frac{\rho_i}{\bar n},\nonumber\\
 (\hat\psi_i^\dagger\hat\psi_j)_\Weyl&=\psi_i^*\psi_j\quad(i\ne j).
\end{align}

To write the $\O(1/\bar n^2)$ Moyal corrections in complex coordinates, we define two bilinear derivative combinations of phase-space functions $A$ and $B$,
\begin{align}
 J_2(A,B)&=2\operatorname{Re}\sum_{ij}\Big[A_{\psi_i\psi_j^*}B_{\psi_i^*\psi_j}
 -A_{\psi_i\psi_j}B_{\psi_i^*\psi_j^*}\Big],\label{eq:BH_J2}\\
 J_3(A;B)&=2\operatorname{Re}\sum_{ij}\Big[A_{\psi_i}A_{\psi_j^*}B_{\psi_i^*\psi_j}
 -A_{\psi_i}A_{\psi_j}B_{\psi_i^*\psi_j^*}\Big],\label{eq:BH_J3}
\end{align}
where subscripts denote partial derivatives. The correction functions of Eq.~\eqref{eq:H2_H3_general} become $H_2=\tfrac18 J_2(H,H)$ and $H_3=\tfrac18 J_3(H;H)$. With $h_{ij}=-J$ for neighboring sites and zero otherwise, the derivatives of Eq.~\eqref{eq:BH_HW} are
\begin{align}\label{eq:BH_blocks}
 H_{\psi_i}&=\sum_jh_{ij}\psi_j^*+g\psi_i^*(\rho_i-1/\bar n),\nonumber\\
 H_{\psi_i\psi_j^*}&=h_{ij}+g\delta_{ij}(2\rho_i-1/\bar n),
\end{align}
while $H_{\psi_i\psi_j}=g\delta_{ij}\psi_i^{*2}$. Substituting these into $J_2$ and $J_3$ yields
\begin{align}
\label{eq:BH_H2}
 H_2&=\frac14\left(\sum_{ij}|H_{\psi_i\psi_j^*}|^2-g^2\sum_i\rho_i^2\right),\\
\label{eq:BH_H3}
 H_3&=\frac14\operatorname{Re}\left(\sum_{ij}H_{\psi_i}H_{\psi_i\psi_j^*}H_{\psi_j^*}-g\sum_i(H_{\psi_i}\psi_i)^2\right).
\end{align}

\subsection{Projection onto fixed particle number}\label{appendix:BH_kernel}\label{appendix:BH_master}

We now compute $\langle\hat O\rangle=\Tr[\hat P_n w(\hat H)\hat O]/\Tr[\hat P_n w(\hat H)]$, where $\hat P_n$ projects onto $\hat n=n$ (App.~\ref{appendix:conservation_laws}). We first evaluate $\Tr[\hat P_n\hat A]$ for a generic operator $\hat A$ with a smooth Weyl symbol, then set $\hat A=w(\hat H)\hat O$ (and $\hat O=\mathbf 1$ for the denominator).

To obtain $(\hat P_n)_\Weyl$, we represent the projector by the contour integral $\hat P_n=\oint\frac{\d z}{2\pi i}\,z^{-n-1}z^{\hat n}$ around $z=0$. Applying Eq.~\eqref{eq:N2W} to $z^{\hat n}={:}e^{(z-1)\hat n}{:}$ gives
\begin{equation}\label{eq:BH_star_exp_N}
 \big(z^{\hat n}\big)_\Weyl=\Big(\frac{2}{1+z}\Big)^{\!N}
 \exp\Big[-2\bar n\rho\,\frac{1-z}{1+z}\Big],
\end{equation}
and evaluating the contour integral yields
\begin{equation}\label{eq:BH_PN_symbol}
 (\hat P_n)_\Weyl(\rho)=(-1)^n2^Ne^{-2\bar n\rho}L_n^{(N-1)}(4\bar n\rho),
\end{equation}
where $L_n^{(N-1)}$ is an associated Laguerre polynomial. Because $(\hat P_n)_\Weyl$ depends only on the total intensity $\rho=\sum_i|\psi_i|^2$ and oscillates rapidly, we expand its integral against a smooth symbol in moments of $\rho$ rather than sampling it pointwise.

Write $\langle A_\Weyl\rangle_\rho$ for the uniform average of $A_\Weyl$ over the sphere $\sum_i|\psi_i|^2=\rho$. Since $(\hat P_n)_\Weyl$ depends only on $\rho$, integrating out the angular coordinates on the sphere in Eq.~\eqref{eq:BH_trace_pairing} reduces $\Tr[\hat P_n\hat A]$ to a radial integral,
\begin{align}\label{eq:BH_radial}
 \Tr[\hat P_n\hat A]&=\int_0^\infty\d\rho\,\mu_n(\rho)\,\langle A_\Weyl\rangle_\rho,\nonumber\\
 \mu_n(\rho)&\equiv\frac{\bar n^N\rho^{N-1}}{(N-1)!}(\hat P_n)_\Weyl(\rho).
\end{align}
To find the moments of $\mu_n(\rho)$, note from Eq.~\eqref{eq:BH_star_exp_N} that for real $|s|<2\bar n$, $e^{s\rho}=(1-s/2\bar n)^{-N}(z^{\hat n})_\Weyl$ with $z=(2\bar n+s)/(2\bar n-s)$. Taking the trace with $\hat P_n$ in the $n$-particle sector of dimension $D_{N,n}=\binom{n+N-1}{N-1}$ gives the moment-generating function
\begin{multline}\label{eq:BH_MGF}
 \int_0^\infty\d\rho\,\mu_n(\rho)\,e^{s\rho}
 =D_{N,n}\\
 \times \exp\!\left[s\rho_n+\frac{N}{8\bar n^2}s^2+\frac{\rho_n}{12\bar n^2}s^3+\O(s^4/\bar n^4)\right],
\end{multline}
with $\rho_n=N(1+1/2\bar n)$. Multiplying Eq.~\eqref{eq:BH_MGF} by $e^{-s\rho_n}/D_{N,n}$ and matching powers of $s$ gives the moments of $\rho-\rho_n$ against the normalized radial weight $\mu_n/D_{N,n}$, which gives $1$, $0$, $N/(4\bar n^2)$, and $\rho_n/(2\bar n^2)$ at orders $0$--$3$, respectively. Expanding $\langle A_\Weyl\rangle_\rho$ in a Taylor series in $\rho-\rho_n$ and integrating term by term then yields
\begin{equation}\label{eq:BH_kernel_lemma}
 \frac{\Tr[\hat P_n\hat A]}{D_{N,n}}
 =\left.\left(1+\frac{N}{8\bar n^2}\partial_\rho^2
 +\frac{\rho_n}{12\bar n^2}\partial_\rho^3\right)\langle A_\Weyl\rangle_\rho\right|_{\rho_n}+\O(\bar n^{-4}).
\end{equation}

We now apply Eq.~\eqref{eq:BH_kernel_lemma} to $\hat A=w(\hat H)\hat O$. Because $\Tr[\hat P_n w(\hat H)\hat O]$ and $(\hat P_n)_\Weyl$ are real for Hermitian $\hat O$, only the real part $\mathcal G_O\equiv\operatorname{Re}([w(\hat H)]_\Weyl\star O_\Weyl)$ contributes. Expanding both $[w(\hat H)]_\Weyl$ [Eq.~\eqref{eq:W_order_2}] and the Moyal product [Eq.~\eqref{eq:star}] through order $1/\bar n^2$ gives
\begin{align}\label{eq:BH_dressed}
 \mathcal G_O={}&wO_\Weyl-\frac{1}{\bar n^2}
 \left(\tfrac12w''H_2+\tfrac13w'''H_3\right)O_\Weyl\nonumber\\
 &-\frac{1}{8\bar n^2}\big(w'J_2+w''J_3\big)+\O(\bar n^{-4}),
\end{align}
with $w$ and its derivatives evaluated at $H$, and Moyal cross terms $J_2\equiv J_2(H,O_\Weyl)$, $J_3\equiv J_3(H;O_\Weyl)$ [Eqs.~\eqref{eq:BH_J2} and~\eqref{eq:BH_J3}], which integrate to zero over full phase space but survive under $(\hat P_n)_\Weyl$. Substituting $\mathcal G_O$ for $A_\Weyl$ in Eq.~\eqref{eq:BH_kernel_lemma}, and keeping only the leading term $wO_\Weyl$ inside the $\O(1/\bar n^2)$ radial derivatives, gives
\begin{align}\label{eq:BH_master}
 &\frac{\Tr[\hat P_n w(\hat H)\hat O]}{D_{N,n}}
 ={}\langle\mathcal G_O\rangle_{\rho_n}\\
 &\qquad+\left.\frac{1}{\bar n^2}\left(\frac N8\partial_\rho^2+
 \frac{\rho_n}{12}\partial_\rho^3\right)
 \langle wO_\Weyl\rangle_\rho\right|_{\rho_n}
 +\O(\bar n^{-4}).\nonumber
\end{align}
Since radial rescaling $\psi_i\to\sqrt{\rho/\rho_n}\psi_i$ preserves the uniform sphere measure, the $\rho$-derivatives of $\langle wO_\Weyl\rangle_\rho$ (at fixed $\bar n,g$) are evaluated directly on the $\rho=\rho_n$ samples before setting $\rho=\rho_n$.

To form the normalized expectation value, write the right-hand side of Eq.~\eqref{eq:BH_master} as $L_O+X_O$, with $L_O=\langle wO_\Weyl\rangle_{\rho_n}$ the leading term and $X_O$ its $\O(1/\bar n^2)$ correction. Dividing by the $\hat O=\mathbf 1$ trace (with $\mathbf 1$ the identity operator) cancels $D_{N,n}$, and expanding the ratio through order $1/\bar n^2$ gives
\begin{equation}\label{eq:BH_expectation}
 \langle\hat O\rangle=\frac{L_O}{L_{\mathbf 1}}
 +\frac{X_O-(L_O/L_{\mathbf 1})X_{\mathbf 1}}{L_{\mathbf 1}}+\O(\bar n^{-4}),
\end{equation}
in which extensive parts of $X_O$ proportional to $L_O$ cancel against $(L_O/L_{\mathbf 1})X_{\mathbf 1}$. We use this linearized form for FIG.~\ref{fig:BH_rotor}; keeping the unexpanded ratio $(L_O+X_O)/(L_{\mathbf 1}+X_{\mathbf 1})$ would retain uncontrolled higher orders, especially when $|X_{\mathbf 1}/L_{\mathbf 1}|$ is large.

\subsection{Numerical evaluation and benchmarks}\label{appendix:BH_benchmarks}

To evaluate Eq.~\eqref{eq:BH_master}, we sample the sphere $\rho=\rho_n$ by Metropolis moves (phase updates, intensity transfers at fixed $\rho_i+\rho_{i+1}$, and global twists) that preserve the uniform measure, using $w(H)$ as an importance weight to concentrate samples inside the energy window and dividing each integrand by $w(H)$ to recover the uniform sphere average. During equilibration, an initially tenfold wider Gaussian is narrowed to its target width. Results at two narrow widths are extrapolated linearly in $\sigma^2\to0$ for the microcanonical limit.

At strong interaction, $\partial_\rho H$ is large on the energy shell, so differentiating a narrow filter $w(H)$ produces large, nearly canceling $\partial_\rho^2$ and $\partial_\rho^3$ terms in Eq.~\eqref{eq:BH_master} that increases the Monte Carlo variance. Since $\hat n=n$ inside the sector, we can shift the Hamiltonian to $\hat H-\mu_0(\hat n-n)/\bar n$ without changing any physics. In phase space this shifts $H\to H-\mu_0(\rho-\rho_n)$ (equivalently $H\to H-\mu_0\rho$, $\bar E\to\bar E-\mu_0\rho_n$), which replaces $H_{\psi_i}\to H_{\psi_i}-\mu_0\psi_i^*$ and $H_{\psi_i\psi_j^*}\to H_{\psi_i\psi_j^*}-\mu_0\delta_{ij}$ in Eq.~\eqref{eq:BH_blocks}, and hence in $H_2,H_3,J_2,J_3$, at fixed $\mu_0$. Choosing $\mu_0$ near the typical radial slope $\partial_\rho H$ suppresses the radial derivatives of $w$. In the simulations we use
\begin{equation}
 \mu_0=-2J+g\left(\frac{\rho_n}{N}-\frac1{\bar n}\right)
 +\frac{eN}{2\bar n\rho_n},
\end{equation}
where $e$ is the excitation energy per site. This shift reduces the sampling error at $g=32J$ and leaves the $g=J$ results unchanged within statistical error.

The quantum references in FIG.~\ref{fig:BH_benchmark} use exact diagonalization up to $D_{N,n}\approx10^5$ (including the $N=6$, $n=24$ spectrum of FIG.~\ref{fig:BH_eth}) and, for larger sectors up to $D_{N,n}\approx2\times10^8$, Gaussian-filtered traces from the kernel polynomial method (KPM) with stochastic trace estimators~\cite{Weisse2006}. Checking KPM against exact filtered traces in the solvable limits $J=0$ and $g=0$ gives relative errors of $10^{-5}$--$10^{-3}$.

For the window-width scan of FIG.~\ref{fig:BH_eth}(b), $10^{11}$ uniform sphere samples resolve the classical result at every width. Because $w''$ and $w'''$ become increasingly noisy as $\sigma$ narrows, we add to each classical result the correction evaluated at the widest window instead: $\bar n\sigma_{\rm ref}=6$ ($\sigma_{\rm ref}=1.5$ for $\bar n=4$), where $\Delta\langle\hat n_i^2\rangle=0.08392(8)$. To bound the error from reusing this correction across widths, denote the two terms of Eq.~\eqref{eq:BH_expectation} by $\langle\hat O\rangle_0=L_O/L_{\mathbf 1}$ and $\Delta\langle\hat O\rangle=(X_O-\langle\hat O\rangle_0 X_{\mathbf 1})/L_{\mathbf 1}$. Because the Gaussian filter satisfies the heat equation $\partial_{\sigma^2}w^G=\tfrac12\partial_{\bar E}^2w^G$, every filtered trace obeys the same relation, giving
\begin{align}
 \partial_{\sigma^2}\Delta\langle\hat O\rangle
 ={}&\tfrac12\Delta\langle\hat O\rangle''+(\ln L_{\mathbf 1})'\Delta\langle\hat O\rangle'+\left(\frac{X_{\mathbf 1}}{L_{\mathbf 1}}\right)'\langle\hat O\rangle_0',
\end{align}
where primes denote derivatives with respect to $\bar E$. At the DOS peak, the resulting relative change across the full scan is about $10^{-5}$, well below the resolved errors of the corrected result.

\section{Eigenstate fluctuations under ETH}\label{appendix:ETH_noise}

In ergodic systems satisfying ETH, matrix elements of a local observable in the energy eigenbasis follow~\cite{DAlessio03052016,patil2026eigenstatethermalization}
\begin{equation}\label{eq:ETH}
 O_{nm}\simeq\bar O(E)\delta_{nm}
 +\frac{f_O(E,\omega)}{\sqrt{\bar g(E)}}R_{nm},
\end{equation}
where $E=(E_n+E_m)/2$, $\omega=(E_n-E_m)/\hbar$, $\bar O(E)$ and $f_O(E,\omega)$ are smooth functions, and $R_{nm}$ is a random variable of zero mean and $\O(1)$ variance. Near $\bar E$, the eigenstate residuals $\delta O_n\equiv O_{nn}-\bar O(E_n)$ have variance
\begin{equation}\label{eq:delta_Oeev_ETH}
 \delta O_{\rm eev}^2
 =\operatorname{Var}(R_{nn})\frac{|f_O(\bar E,0)|^2}{\bar g(\bar E)}
 \sim\frac{\Delta}{\hbar\Gamma}\,\delta O_{\bar E}^2,
\end{equation}
where $\Delta=1/\bar g(\bar E)$ is the mean level spacing, $\Gamma$ is the characteristic width of $|f_O(\bar E,\omega)|^2$, and $\delta O_{\bar E}^2=\hbar\int\d\omega\,|f_O(\bar E,\omega)|^2$ is its total weight. By Weyl's law, $\bar g(\bar E)\simeq\V(\bar E)/(2\pi\hbar)^N\propto\hbar^{-N}$, so $\Delta\propto\hbar^N$ is exponentially small in the number of degrees of freedom $N$. For large $N$, $\delta O_{\rm eev}\propto\hbar^{(N-1)/2}$ is therefore exponentially suppressed and parametrically smaller than $\O(\hbar^2)$, so the $\O(\hbar^2)$ expansion is meaningful even for a single eigenstate. Conversely, $\delta O_{\rm eev}$ grows with the Thouless time $1/\Gamma$ and ceases to be small when $\hbar\Gamma$ approaches $\Delta$, i.e., when ETH breaks down.

Averaging over a stationary ensemble with weights $p_n=w(E_n)/\Z$ suppresses these fluctuations further. The ensemble average has fluctuation $\epsilon_{\rm ETH}=\sum_np_n\delta O_n$, and neglecting correlations between distinct $\delta O_n$ within a classically narrow window gives~\cite{patil2026eigenstatethermalization}
\begin{equation}\label{eq:Var_eps_diag_appendix}
 \operatorname{Var}(\epsilon_{\rm ETH})
 \simeq\delta O_{\rm eev}^2\sum_np_n^2
 =\frac{\delta O_{\rm eev}^2}{N_{\rm eff}},
\end{equation}
with $N_{\rm eff}=1/\sum_np_n^2$. For a Gaussian window of width $\sigma\gg\Delta$ and nearly constant $\bar g$, replacing sums by integrals gives
\begin{equation}
 N_{\rm eff}
 \simeq\frac{[\int\d E\,w(E)\bar g(E)]^2}{\int\d E\,w(E)^2\bar g(E)}
 \simeq 2\sqrt\pi\,\sigma\bar g(\bar E),
\end{equation}
so the rms ensemble error scales as $\bar g(\bar E)^{-1}$ at fixed $\sigma$. Equation~\eqref{eq:Var_eps_diag_appendix} gives the dashed lines in FIG.~\ref{fig:BH_eth}(b), using $\delta O_{\rm eev}$ measured from the spectrum.

\bibliography{references}

\end{document}